\documentclass[onecolumn,12pt,twoside]{IEEEtran}

\IEEEoverridecommandlockouts

\usepackage{adjustbox}
\usepackage{algorithm}
\usepackage{algorithmic}
\usepackage{amsfonts}
\usepackage{amsthm}
\usepackage{amssymb}
\usepackage{array}
\usepackage{bm}
\usepackage{booktabs}
\usepackage{cite}
\usepackage[cmex10]{amsmath}
\usepackage{diagbox}
\usepackage{enumerate}
\usepackage{footnote}
\usepackage{framed}
\usepackage{float}
\usepackage{graphicx}
\usepackage{indentfirst}
\usepackage{lineno}
\usepackage{multicol}
\usepackage{multirow}
\usepackage{setspace}
\usepackage{subeqnarray}
\usepackage{threeparttable}
\makesavenoteenv{tabular}
\usepackage{url}
\usepackage{xcolor}
\usepackage{tikz}
\usetikzlibrary{trees}
\usepackage[hidelinks,bookmarksnumbered]{hyperref}
\hypersetup{
  pdftitle={Query-Length Optimization for Optimal Prefix Codes in Random Access Storage},
  pdfauthor={Teng Lu, Xuan He, Sian-Jheng Lin, Xiaohu Tang, Xiao Ma}
}

\newcommand{\mb}{\mathbf}

\newtheorem{theorem}{\textbf{Theorem}}
\newtheorem{lemma}{\textbf{Lemma}}
\newtheorem{proposition}{\textbf{Proposition}}

\newtheorem{definition}{\textbf{Definition}}
\newtheorem{example}{\textbf{Example}}
\newtheorem{remark}{\textbf{Remark}}

\newtheorem{construction}{\textbf{Construction}}
\newtheorem{problem}{\textbf{Problem}}

\allowdisplaybreaks[0]

\usepackage{flafter}
\AtBeginDocument{\raggedbottom}
\ifdefined\pdfgentounicode
  \input{glyphtounicode}
\fi
\makeatletter
\def\@IEEEstatictitlevskip{{\normalfont\normalsize\vskip\baselineskip}}
\makeatother

\begin{document}

\title{Query-Length Optimization for Optimal Prefix Codes in Random Access Storage}

\author{%
\IEEEauthorblockN{Teng Lu$^\dag$,
Xuan He$^\ast$,
Sian-Jheng Lin$^\ddagger$,
Xiaohu Tang$^\ast$,
and Xiao Ma$^\dag$
}\\
\IEEEauthorblockA{$^\dag$School of Computer Science and Engineering\\
Guangdong Key Laboratory of Information Security Technology\\
Sun Yat-sen University,
Guangzhou 510006, P. R. China}\\
\IEEEauthorblockA{$^\ast$Information Coding and Transmission Key Lab of Sichuan Province, \\
Southwest Jiaotong University, Chengdu {\rm 611756}, China}\\
\IEEEauthorblockA{$^\ddagger$School of Cyber Science and Technology\\
University of Science and Technology of China,
Hefei, China}\\
Email: luteng@mail.sysu.edu.cn, xhe@swjtu.edu.cn, sjlin@ustc.edu.cn,\\
xhutang@swjtu.edu.cn, maxiao@mail.sysu.edu.cn
}

{\setstretch{1}\maketitle}

\IEEEpeerreviewmaketitle

\begin{abstract}
Huffman coding minimizes expected codeword length, but this classical criterion does not generally determine a unique prefix code. Codes that are equivalent in compression efficiency can have different prefix-tree structures and, consequently, different costs for identifying codeword boundaries. In random access, once the decoder is positioned at the beginning of an intervening variable-length codeword, skipping it requires only its length rather than full symbol recovery, and the length can sometimes be determined from a prefix shorter than the complete codeword. We therefore define the query length as the minimum number of leading bits required to determine a codeword's length from the codebook.

We minimize average query length within the class of prefix codes that attain the minimum expected codeword length. For a prescribed optimal codeword-length distribution, we derive an explicit tight lower bound and give a deterministic construction that attains it. Both the optimum value and a corresponding prefix tree can be obtained in $O(N)$ time. We then optimize over all optimal codeword-length distributions using exact reduced-state enumeration and develop an $O(N^2)$ single-path greedy policy as a lower-complexity alternative. Experiments on eight files from standard compression corpora show that, relative to an unmodified creation-order Huffman construction, the average query length is reduced by $15.8\%$--$39.6\%$, with an unweighted mean reduction of approximately $30.9\%$, while the minimum expected codeword length is preserved. Experiments on structured dyadic-weight distributions with recurrent Huffman ties further demonstrate the benefit of distribution selection beyond fixed-distribution query-length optimization.
\end{abstract}


\section{Introduction}

Data compression is fundamental to reducing the storage and transmission costs of large data collections.
Prefix codes, particularly Huffman codes, are widely used because they combine effective lossless compression
with simple sequential decoding. For a known source distribution, an \emph{optimal prefix code} is any prefix
code attaining the minimum expected codeword length, and Huffman's algorithm provides the classical
construction of such codes~\cite{Huffman1952}. The structure of optimal prefix codes has been studied extensively~\cite{Gallager1978,Gallager1975,Capocelli1986,Moffat2019}.
Although Huffman coding completely solves the classical objective of minimizing expected codeword length,
that objective does not generally determine a unique prefix code. Different optimal codes may have different
prefix-tree topologies, and admissible Huffman choices may even lead to different optimal codeword-length
distributions, while all such codes retain the same minimum expected codeword length. Thus, classical
expected-codeword-length optimality leaves residual structural freedom that does not affect the minimum
expected codeword length but can matter to other code-level objectives.

This residual freedom becomes relevant when compressed data are accessed rather than decoded sequentially
in their entirety. Many storage applications retrieve only one or a few items on demand. With variable-length
prefix codes, a data item's logical index has no fixed correspondence to its bit position in the compressed
stream, so accessing a target item may require inspecting several preceding codewords. Supporting such random
or direct access without sacrificing compression efficiency is therefore a fundamental problem in
compressed-data storage. In particular, prefix codes that are indistinguishable under the classical
average-length objective need not be equally efficient for identifying the boundaries of intervening codewords.

In such an access operation, an index, block boundary, or application-level pointer may place the decoder at
the beginning of a codeword near the target. Reaching the target can then require stepping over one or more
intervening variable-length codewords. Fully recovering the associated source symbols is unnecessary.
It is sufficient to determine the current codeword length and advance by that many bits. Because the length can
sometimes be identified before the entire codeword is read, we define the \emph{query length} as the minimum
number of leading bits required to determine a codeword's length from the codebook. The average query length
is the corresponding probability-weighted length-identification cost.
Crucially, optimal prefix codes with the same minimum expected codeword length, and even with the same
codeword-length distribution, may have different average query lengths because of their different prefix-tree
topologies. Hence, reaching the classical average-length optimum does not exhaust the code-design problem
when codeword-boundary identification is also relevant. We therefore consider the secondary optimization
problem of minimizing average query length over codes that already attain the minimum possible expected
codeword length. This is not a rate--access tradeoff: compression optimality is fixed first, and query length is
improved only within the set of compression-optimal codes. Our metric addresses one specific component of
random access: advancing from a known codeword boundary through intervening variable-length codewords. It
does not replace the index, block pointer, or other navigation mechanism that first locates such a boundary,
nor does it model the total end-to-end latency of a random-access operation.

Existing methods for supporting such access mainly operate at the levels of navigation structures, storage
layouts, or compressed representations. Auxiliary-structure approaches include sampling, rank/select
dictionaries, and block pointers~\cite{Moffat1997,Adas2015,Navarro2016}. Alternative-representation
approaches include Directly Addressable Codes~\cite{Brisaboa2013} and wavelet-tree-based
methods~\cite{Kulekci2013}. To avoid the space overhead of auxiliary navigation structures, Wang
\emph{et al.} rearrange a prefix-coded stream into blocks and develop a lookup-table-based access algorithm
that supports direct access without additional data space~\cite{Wang2023}. For canonical Huffman codes,
their scheme exploits the fact that a codeword length can be identified from only a prefix of the codeword,
thereby reducing the number of bits read during access. This demonstrates that the prefix length required for
codeword-length identification directly affects random-access read cost. Their framework, however, treats the
input prefix code as given and focuses on the organization and access of the encoded stream. It does not
address how the input codebook should be selected from all prefix codes attaining the minimum expected
codeword length so as to minimize this length-identification cost.

The same inter-codeword boundary dependency also constrains parallel decompression. Representative
approaches include multiple-symbol parallel decoding, concurrent decoding trials at candidate bit positions,
and massively parallel self-synchronizing Huffman decoding on GPUs~\cite{Nikara2004,Johnston2017,Weissenberger2018,Shchebetov2026}.
These methods generally treat the codebook as given.
Related
information-theoretic studies of locally decodable source coding instead consider block- or sequence-level
recovery and characterize rate--locality tradeoffs under different access
models~\cite{Chandar2009,Makhdoumi2015,Mazumdar2015,Tatwawadi2018,Vatedka2020,Pananjady2018}.
Complementary to these lines of work, we retain scalar binary prefix coding and the minimum expected
codeword length, and optimize the codebook-level leading-bit cost of codeword-length identification while
treating storage layout, navigation mechanisms, and decoder architecture as given.

The remaining optimization freedom has two distinct levels. At the first level, even after an optimal
codeword-length distribution is fixed, different prefix-tree realizations can incur different query costs. Thus,
this level is not merely a Huffman tie-breaking problem. At the second level, a source distribution may admit
multiple optimal codeword-length distributions, and their minimum attainable query costs can also differ. We
therefore first optimize the prefix-tree topology for a prescribed optimal distribution and then select among
all optimal distributions over the entire class of optimal prefix codes. Equivalently, the classical objective
first restricts attention to the set of minimum-average-length codes, and our objective refines this set by
selecting the code with minimum average query length.

The main contributions are summarized as follows.
\begin{itemize}
\item
\textbf{Exact query-length optimization for a prescribed optimal codeword-length distribution.}
We show that nontrivial query-length optimization remains even after the optimal codeword-length distribution
is fixed. For any prescribed optimal codeword-length distribution, the nonincreasing probability order
determines the symbol-to-codeword-length assignment up to permutations of equal-probability symbols. We
characterize each codeword's query length by the root depth of its maximal perfect subtree, derive an explicit
lower bound on the average query length of every compatible prefix-tree realization, and give a deterministic
construction that attains the bound. Thus, the fixed-distribution problem is solved exactly. Both the optimum
value and an attaining prefix tree can be obtained in $O(N)$ time, where $N$ is the number of source symbols.

\item
\textbf{Global optimization over the entire class of compression-optimal prefix codes.}
Known length-realizability results guarantee that every optimal codeword-length distribution has at least one
Huffman realization~\cite{AbuMostafaMcEliece2000,Manickam2019}. We use admissible minimum-weight merge
sequences only to generate all distinct optimal distributions, represent partial merge forests by reduced states
to remove equivalent histories, and evaluate every terminal distribution using the fixed-distribution result.
The resulting enumeration is exact and returns an optimal prefix code with globally minimum average query
length, although its worst-case state space can be exponential. As a scalable alternative, we develop an
$O(N^2)$ single-path greedy policy based on probability-weighted query-cost increments. The policy preserves
optimality in average codeword length but does not, in general, guarantee global optimality in average query
length.

\item
\textbf{Empirical significance of the structural freedom left by average-length optimality.}
Experiments on eight files from standard compression corpora and structured dyadic-weight distributions with recurrent Huffman ties evaluate the two
optimization levels and the single-path greedy policy. On the real-data sources, relative to an unmodified creation-order Huffman tree,
the globally minimum average query length is reduced by $15.8\%$--$39.6\%$, with an unweighted mean reduction of
approximately $30.9\%$, while the average codeword length remains optimal. Most of this gain comes from optimizing the prefix-tree realization for a prescribed optimal length
distribution, with an additional distribution-selection gain on \texttt{grammar}.
The structured dyadic-weight experiments further show that selecting among
different optimal codeword-length distributions can materially affect the attainable query cost. The greedy
policy attains the exact minimum on all eight real-data sources and reduces the mean query cost relative to the fixed-distribution optimum for the creation-order baseline in the structured dyadic-weight experiments, although a gap to the exact optimum remains.
\end{itemize}

Overall, the results refine the classical notion of expected-codeword-length optimality: structural choices that
are interchangeable with respect to expected codeword length need not be interchangeable with respect to
codeword-length identification. The proposed framework exploits this otherwise unused freedom to improve
boundary-identification efficiency while preserving optimal compression exactly.

The remainder of the paper is organized as follows. Section~II introduces notation, optimal prefix codes,
prefix trees, the random-access scenario, and the query-length metric. Section~III establishes the tight
fixed-distribution bound and gives a deterministic $O(N)$-time construction that attains it. Section~IV
formulates the global distribution-selection problem, develops exact reduced-state enumeration, and presents
the $O(N^2)$ single-path greedy policy. Section~V reports experimental results, and Section~VI concludes
the paper.

\section{Preliminaries}
\label{sec:preliminary}

This section introduces the notations and basic definitions used throughout the paper, including source symbols,
codebooks, prefix codes, prefix trees, and optimal prefix codes.  We then describe the
random-access operation that motivates the query-length metric.

{Consider a source alphabet $S=\{s_1,\ldots,s_N\}$ with probability distribution
$\mb p=(p_1,\ldots,p_N)$ satisfying $\sum_{i=1}^N p_i=1$.} Throughout the paper, without loss of
generality, we assume
\begin{equation}
 p_1\ge p_2\ge\cdots\ge p_N>0.
\label{eq:prob-ordering}
\end{equation}

All codes considered in this paper are binary. A codebook is denoted by
$C=\{\mb c_1,\ldots,\mb c_N\}$, where $\mb c_i$ is the codeword assigned to $s_i$.
For a code $C$, let $\ell_i(C)\triangleq |\mb c_i|$ and write $\ell_i$ when the code is clear. Let
$L_{\max}\triangleq\max_i \ell_i$. The expected codeword length is
\begin{equation}
L_{\mathrm{avg}}(C)\triangleq\sum_{i=1}^N p_i \ell_i.
\label{eq:lavg}
\end{equation}
The vector $\bm{\ell}(C)=(\ell_1(C),\ldots,\ell_N(C))$, abbreviated as
$\bm{\ell}=(\ell_1,\ldots,\ell_N)$ when $C$ is clear, is called the
\emph{symbol-to-codeword-length assignment}, or \emph{codeword-length assignment} for short.
Its \emph{codeword-length distribution} is
$\mb n(\bm{\ell})=(n_0(\bm{\ell}),n_1(\bm{\ell}),\ldots,n_{L_{\max}}(\bm{\ell}))$, where
\begin{equation}
    n_j(\bm{\ell})
    \triangleq
    \bigl|\{i:\ell_i=j\}\bigr|,
    \qquad 0\le j\le L_{\max}.
\label{eq:length-to-distribution}
\end{equation}
For a code $C$, we write $\mb n(C)\triangleq\mb n(\bm{\ell}(C))$. When no ambiguity arises,
we simply write $\mb n=(n_0,n_1,\ldots,n_{L_{\max}})$. For a distribution $\mb n$, let
$L_{\max}(\mb n)\triangleq\max\{j:n_j>0\}$, abbreviated as $L_{\max}$ when $\mb n$ is clear.

\subsection{Prefix Codes, Prefix Trees, and Optimal Prefix Codes}
\label{subsec:prefix-codes-trees}

We begin with the prefix condition.  For binary strings $\mb u$ and $\mb v$, write
$\mb u\preceq \mb v$ if $\mb u$ is a prefix of $\mb v$.

\begin{definition}[Prefix Code]
\label{def:prefix-code}
{For the probability distribution $\mb p$ on $S$, a prefix code is an injective assignment
$s_i\mapsto \mb c_i$ such that, for any distinct $i$ and $j$, neither
$\mb c_i\preceq \mb c_j$ nor $\mb c_j\preceq \mb c_i$ holds. We write
$C=\{\mb c_1,\ldots,\mb c_N\}$ and denote the set of all such prefix codes by
$\mathcal C_{\mathrm{pre}}(\mb p)$.}
\end{definition}

A prefix code can be represented by a rooted binary tree, which records how binary codewords share common prefixes.

\begin{definition}[Prefix Tree]
\label{def:prefix-tree}
A prefix tree for a code $ C$ is a rooted binary tree in which the two edges between any
internal node and its two children are labeled by $0$ and $1$ in some order.  The leaves are in
one-to-one correspondence with source symbols. The codeword of a symbol is the sequence of edge
labels on the unique root-to-leaf path, and the codeword length is the depth of the corresponding
leaf.  A prefix tree is called \emph{full} if each internal node has two children.
\end{definition}

In this representation, a common prefix corresponds to an internal node, and a codeword corresponds
to a leaf.  Once the feasible class of prefix codes has been specified, the classical compression objective is
to minimize the expected codeword length over this class.

\begin{definition}[Optimal Prefix Code]
\label{def:optimal-prefix-code}
{For the probability distribution $\mb p$, an optimal prefix code is a code
$C^*\in\mathcal C_{\mathrm{pre}}(\mb p)$ satisfying
\begin{equation}
L_{\mathrm{avg}}(C^*)=
\min_{C\in\mathcal C_{\mathrm{pre}}(\mb p)}
L_{\mathrm{avg}}(C).
\label{eq:optimal-prefix-code-def}
\end{equation}
The set of all optimal prefix codes for $\mb p$ is denoted by
$\mathcal C_{\mathrm{pre}}^{\mathrm{opt}}(\mb p)$.}
\end{definition}

Definition~\ref{def:optimal-prefix-code} specifies the optimization target. For each current rooted tree
\(U\), define its weight \(w(U)\) as the sum of the probabilities of all source-symbol leaves in \(U\).
In particular, a singleton tree containing only \(s_i\) has weight \(p_i\). At any iteration, an
unordered pair of current trees is called \emph{admissible} if its weights are the two smallest current
weights, counting multiplicity. If the minimum weight occurs at least twice, any two instances in the
minimum-weight group form an admissible pair. If the minimum weight is unique, it must be paired with
an instance of the second-smallest weight. Huffman's algorithm constructs an optimal prefix code by
repeatedly merging an admissible pair. Tied weights may therefore yield several admissible merge
sequences.

\begin{algorithm}[!htbp]
\caption{Huffman Merging Algorithm}
\label{alg:huffman-algorithm}
\begin{algorithmic}[1]

\REQUIRE Source symbols \(s_1,\ldots,s_N\) and probabilities \(p_1,\ldots,p_N\)
\ENSURE A prefix tree and its codebook \( C\)
\STATE Initialize a forest \(\mathcal F\) with \(N\) singleton rooted trees, where the singleton tree \(U_i\) associated with \(s_i\) has weight \(w(U_i)=p_i\).
\WHILE{\(\mathcal F\) contains more than one tree}
    \STATE {Choose an admissible pair of trees \(\{U,V\}\).}
    \STATE {If several admissible pairs exist, choose one according to an arbitrary or prescribed tie-breaking rule.}
    \STATE Create a new rooted tree \(W\) by adding a new root whose two child subtrees are \(U\) and \(V\), and set \(w(W)=w(U)+w(V)\).
    \STATE Replace \(U\) and \(V\) in \(\mathcal F\) by \(W\).
\ENDWHILE
\STATE Label the two edges between each internal node and its children by \(0\) and \(1\) in an arbitrary order.
\STATE For each symbol \(s_i\), set \(\mb c_i\) to be the label sequence on the root-to-leaf path ending at \(s_i\).
\STATE \textbf{return} the resulting prefix tree and codebook \( C=\{\mb c_1,\ldots,\mb c_N\}\).

\end{algorithmic}
\end{algorithm}

\begin{definition}[Huffman Code]
\label{def:huffman-code}
A Huffman code is any prefix code obtained from Algorithm~\ref{alg:huffman-algorithm} under an
admissible sequence of minimum-weight merges and an arbitrary assignment of $0/1$ labels to sibling
edges.
\end{definition}

Huffman's theorem states that each code produced by Algorithm~\ref{alg:huffman-algorithm} is an
optimal prefix code in the sense of Definition~\ref{def:optimal-prefix-code}~\cite{Huffman1952}.
The output of the algorithm, however, is not necessarily unique: different admissible minimum-weight
choices may lead to different final prefix trees, as illustrated next.

\begin{figure}[!htbp]
\centering
\tikzstyle{treenode}=[circle,fill,inner sep=1.25pt]
\tikzstyle{leaf}=[font=\scriptsize,inner sep=1pt]
\tikzstyle{edgelabel}=[font=\scriptsize,inner sep=0.7pt]

\begin{minipage}{0.31\linewidth}
\centering
\begin{tikzpicture}[scale=0.82,
  edge from parent/.style={draw},
  level distance=0.85cm,
  level 1/.style={sibling distance=2.6cm},
  level 2/.style={sibling distance=1.25cm},
  level 3/.style={sibling distance=0.72cm}]
\node[treenode] {}
 child { node[treenode] {}
   child { node[leaf] {$s_1$} edge from parent node[edgelabel,left] {$0$} }
   child { node[treenode] {}
     child { node[leaf] {$s_3$} edge from parent node[edgelabel,left] {$0$} }
     child { node[leaf] {$s_4$} edge from parent node[edgelabel,right] {$1$} }
     edge from parent node[edgelabel,right] {$1$}
   }
   edge from parent node[edgelabel,left] {$0$}
 }
 child { node[treenode] {}
   child { node[leaf] {$s_2$} edge from parent node[edgelabel,left] {$0$} }
   child { node[treenode] {}
     child { node[leaf] {$s_5$} edge from parent node[edgelabel,left] {$0$} }
     child { node[leaf] {$s_6$} edge from parent node[edgelabel,right] {$1$} }
     edge from parent node[edgelabel,right] {$1$}
   }
   edge from parent node[edgelabel,right] {$1$}
 };
\end{tikzpicture}

\vspace{1mm}
(a) $T_a$
\end{minipage}
\hfill
\begin{minipage}{0.31\linewidth}
\centering
\begin{tikzpicture}[scale=0.82,
  edge from parent/.style={draw},
  level distance=0.85cm,
  level 1/.style={sibling distance=2.6cm},
  level 2/.style={sibling distance=1.25cm},
  level 3/.style={sibling distance=0.72cm}]
\node[treenode] {}
 child { node[treenode] {}
   child { node[leaf] {$s_1$} edge from parent node[edgelabel,left] {$0$} }
   child { node[leaf] {$s_2$} edge from parent node[edgelabel,right] {$1$} }
   edge from parent node[edgelabel,left] {$0$}
 }
 child { node[treenode] {}
   child { node[treenode] {}
     child { node[leaf] {$s_3$} edge from parent node[edgelabel,left] {$0$} }
     child { node[leaf] {$s_4$} edge from parent node[edgelabel,right] {$1$} }
     edge from parent node[edgelabel,left] {$0$}
   }
   child { node[treenode] {}
     child { node[leaf] {$s_5$} edge from parent node[edgelabel,left] {$0$} }
     child { node[leaf] {$s_6$} edge from parent node[edgelabel,right] {$1$} }
     edge from parent node[edgelabel,right] {$1$}
   }
   edge from parent node[edgelabel,right] {$1$}
 };
\end{tikzpicture}

\vspace{1mm}
(b) $T_b$
\end{minipage}
\hfill
\begin{minipage}{0.31\linewidth}
\centering
\begin{tikzpicture}[scale=0.82,
  edge from parent/.style={draw},
  level distance=0.85cm,
  level 1/.style={sibling distance=2.6cm},
  level 2/.style={sibling distance=1.25cm},
  level 3/.style={sibling distance=0.78cm},
  level 4/.style={sibling distance=0.55cm}]
\node[treenode] {}
 child { node[treenode] {}
   child { node[leaf] {$s_1$} edge from parent node[edgelabel,left] {$0$} }
   child { node[leaf] {$s_2$} edge from parent node[edgelabel,right] {$1$} }
   edge from parent node[edgelabel,left] {$0$}
 }
 child { node[treenode] {}
   child { node[leaf] {$s_3$} edge from parent node[edgelabel,left] {$0$} }
   child { node[treenode] {}
     child { node[leaf] {$s_4$} edge from parent node[edgelabel,left] {$0$} }
     child { node[treenode] {}
       child { node[leaf] {$s_5$} edge from parent node[edgelabel,left] {$0$} }
       child { node[leaf] {$s_6$} edge from parent node[edgelabel,right] {$1$} }
       edge from parent node[edgelabel,right] {$1$}
     }
     edge from parent node[edgelabel,right] {$1$}
   }
   edge from parent node[edgelabel,right] {$1$}
 };
\end{tikzpicture}

\vspace{1mm}
(c) $T_c$
\end{minipage}
 \caption{Three optimal prefix-tree topologies for the probability vector $(p_1,p_2,p_3,p_4,p_5,p_6)=(0.35,\allowbreak 0.25,\allowbreak 0.15,\allowbreak 0.1,\allowbreak 0.075,\allowbreak 0.075)$. Edge labels indicate code bits and leaf labels indicate source symbols. These three trees are optimal prefix-code trees for this probability vector. $T_a$ and $T_b$ have the same optimal codeword-length distribution but different tree topologies, while $T_c$ has a different optimal codeword-length distribution.}
\label{fig:three-prefix-trees-new-example}
\end{figure}
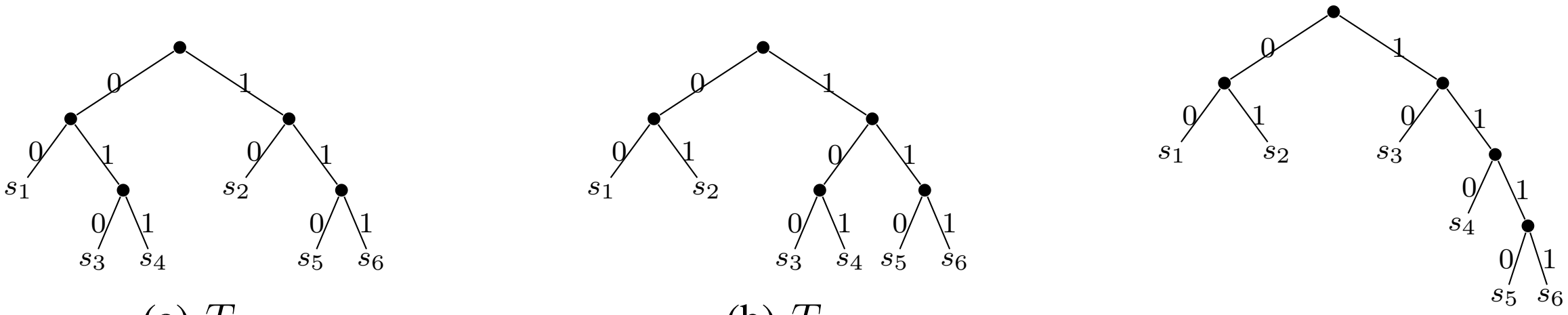

\begin{example}[Huffman merging with admissible choices]
\label{ex:huffman-running-example}
Consider the probability vector
\begin{equation}
(p_1,p_2,p_3,p_4,p_5,p_6)=(0.35,0.25,0.15,0.1,0.075,0.075).
\label{eq:example-prob-vector}
\end{equation}
Algorithm~\ref{alg:huffman-algorithm} first merges the two components of weight $0.075$.  The new
component has weight $0.15$.  At a later step, several current components may have the same minimum or
second-minimum weight, and hence more than one admissible pair can be selected.  Continuing the algorithm
with different admissible choices gives different final prefix trees.  Fig.~\ref{fig:three-prefix-trees-new-example}
shows three possible outputs.
\end{example}

For every nontrivial prefix code, $n_0=0$. Since all source probabilities are positive, every optimal
prefix code can be represented by a full tree. Its codeword-length distribution satisfies
\begin{equation}
    \sum_{j=0}^{L_{\max}}n_j=N,
    \qquad
    \sum_{j=0}^{L_{\max}}n_j2^{-j}=1.
\label{eq:distribution-size-kraft}
\end{equation}
The second equality is the Kraft equality~\cite{Moffat2019}.

For optimal prefix codes, a strictly larger probability cannot be assigned a strictly greater codeword
length. Indeed, if $p_i>p_k$ but $\ell_i>\ell_k$, exchanging the two assigned codewords changes the expected
codeword length by
\[
    (p_i-p_k)(\ell_k-\ell_i)<0,
\]
which contradicts optimality. Therefore, for a prescribed optimal codeword-length distribution $\mb n$, the
standing probability order determines the symbol-to-codeword-length assignment up to permutations of
equal-probability symbols. We denote the set of optimal codeword-length distributions by
\begin{equation}
    \mathcal N_{\mathrm{opt}}
    \triangleq
    \bigl\{\mb n(C):C\in\mathcal C_{\mathrm{pre}}^{\mathrm{opt}}(\mb p)\bigr\},
\label{eq:optimal-length-distribution-set}
\end{equation}
where trailing zero entries are omitted.

For later use, let $T$ be a rooted full binary tree with $M$ leaves, each carrying a positive weight.
Its \emph{leaf-weight vector} is
\begin{equation}
    \mb p(T)
    \triangleq
    \bigl(p_1(T),\ldots,p_M(T)\bigr),
    \qquad
    p_1(T)\ge\cdots\ge p_M(T)>0,
\label{eq:tree-leaf-weight-vector}
\end{equation}
where the leaf weights are arranged in nonincreasing order. For each $d\ge0$, let
\begin{equation}
    n_d(T)
    \triangleq
    \bigl|\{v:v\text{ is a leaf at depth }d\text{ of }T\}\bigr|,
\label{eq:tree-leaf-depth-count}
\end{equation}
and write
\begin{equation}
    \mb n(T)
    \triangleq
    \bigl(n_0(T),n_1(T),\ldots\bigr),
\label{eq:tree-leaf-depth distribution}
\end{equation}
where trailing zero entries are omitted. We call $\mb n(T)$ the \emph{leaf-depth distribution} of
$T$. For a prefix tree, leaf depths are exactly codeword lengths. Hence its leaf-depth distribution is also
the codeword-length distribution of the represented code, while its leaf-weight vector is the source
probability vector after nonincreasing ordering.

\subsection{Random-Access Scenario and Query Length}
\label{subsec:random-access-scenario}
\label{subsec:query}

We now describe the random-access setting considered in this paper.  Suppose a compressed text is represented
as a source sequence
\begin{equation}
\mb T=(x_1,x_2,\ldots,x_M)\in S^M,
\end{equation}
where $x_t$ denotes the source symbol at position $t$.  For a source symbol $x_t=s_i$, write
$\mb c(x_t)=\mb c_i$ for its codeword.  The encoded bit stream is
\begin{equation}
\mb B=\mb c(x_1)\,\mb c(x_2)\cdots \mb c(x_M).
\label{eq:encoded-stream}
\end{equation}
If one wants to access the $t$-th source symbol in the compressed stream $\mb B$, the first difficulty is
to locate the beginning of the $t$-th codeword.  Its starting bit position is
\begin{equation}
\operatorname{start}(t)=1+\sum_{r<t}|\mb c(x_r)| .
\label{eq:start-position}
\end{equation}
Since prefix codes are variable-length codes, this position is generally not determined by the index $t$
alone.  A straightforward way to find $\operatorname{start}(t)$ is to sequentially decode
$x_1,x_2,\ldots,x_{t-1}$.  This is more than what is needed for locating the $t$-th codeword: to skip the
preceding codewords, the decoder only needs to know their codeword lengths.  Moreover, the length of a
codeword can sometimes be determined before all of its bits have been read.  Thus a short prefix of the
current codeword may already be enough to determine how many bits belong to that codeword.

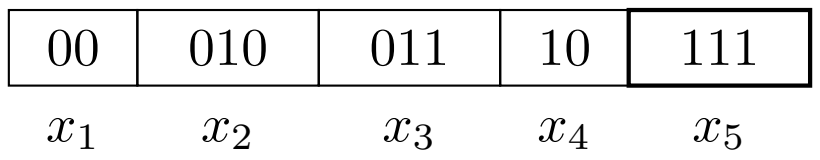
\begin{figure}[!htbp]
\centering
\begin{tikzpicture}[font=\small,>=stealth]
  \draw (0,0) rectangle (0.85,0.5);    \node at (0.425,0.25) {$00$};
  \draw (0.85,0) rectangle (2.05,0.5); \node at (1.45,0.25) {$010$};
  \draw (2.05,0) rectangle (3.25,0.5); \node at (2.65,0.25) {$011$};
  \draw (3.25,0) rectangle (4.10,0.5); \node at (3.675,0.25) {$10$};
  \draw[thick] (4.10,0) rectangle (5.30,0.5); \node at (4.70,0.25) {$111$};
  \node at (0.425,-0.32) {$x_1$};
  \node at (1.45,-0.32) {$x_2$};
  \node at (2.65,-0.32) {$x_3$};
  \node at (3.675,-0.32) {$x_4$};
  \node at (4.70,-0.32) {$x_5$};
\end{tikzpicture}
\caption{An encoded bit stream consisting of five consecutive codewords, where the target of random access is $x_5$.}
\label{fig:random-access-example}
\end{figure}

Fig.~\ref{fig:random-access-example} illustrates this situation.  The following example shows how the
prefixes of the preceding codewords can be inspected to locate the target codeword without fully decoding all
preceding source symbols.

\begin{example}[Length identification for locating a target codeword]
\label{ex:random-access-boundary}
Consider the codebook induced by $T_a$ in Fig.~\ref{fig:three-prefix-trees-new-example}(a):
\[
s_1\mapsto 00,\quad
s_2\mapsto 10,\quad
s_3\mapsto 010,\quad
s_4\mapsto 011,\quad
s_5\mapsto 110,\quad
s_6\mapsto 111.
\]
Let the source text be
\[
\mb T=(s_1,s_3,s_4,s_2,s_6).
\]
Then the encoded stream is
\[
\mb B=00\,010\,011\,10\,111,
\]
as shown in Fig.~\ref{fig:random-access-example}.  Suppose we want to access the fifth source symbol
$x_5$.  A full sequential decoder would read and decode the preceding four codewords, which occupy
$2+3+3+2=10$ bits.  For locating $x_5$, however, it is enough to determine the lengths of these four
codewords.

For the codebook above, the length of each codeword can be determined after reading two leading bits:
$00$ determines a length-$2$ codeword, $10$ determines a length-$2$ codeword, $01$ determines a length-$3$
codeword, and $11$ determines a length-$3$ codeword.  Therefore, for the text
$(s_1,s_3,s_4,s_2,s_6)$, the decoder can determine the lengths of the preceding codewords by inspecting
\[
2+2+2+2=8
\]
leading bits in total, and then it advances by the determined codeword lengths
$2+3+3+2=10$ bits to reach the start of $x_5$.  The number of leading bits needed to determine the length
of a current codeword is the local quantity formalized next.
\end{example}

We now formalize the number of leading bits needed to determine the current codeword length as the query
length.  For a binary string $\mb u$, let
\begin{equation}
 C(\mb u)\triangleq \{\mb c_j\in C:\mb u\preceq \mb c_j\}
\label{eq:prefix-candidate-set}
\end{equation}
be the set of codewords having prefix $\mb u$.  Also let $\operatorname{pref}(\mb c_i,k)$ denote the first
$k$ bits of $\mb c_i$, with $\operatorname{pref}(\mb c_i,0)$ equal to the empty string.

\begin{definition}[Query Length, Query-Length Vector, and Average Query Length]
\label{def:query}
For a code $C$ and a codeword $\mb c_i$ of length $\ell_i$, the \emph{query length}
$q_i(C)$ of $\mb c_i$ is
\begin{equation}
q_i(C)\triangleq \min\left\{k\in\{0,1,\ldots,\ell_i\}:
|\mb c_j|=\ell_i\;\text{for each}\; \mb c_j\in
 C\bigl(\operatorname{pref}(\mb c_i,k)\bigr)\right\}.
\label{eq:query-def}
\end{equation}
The \emph{query-length vector} and \emph{average query length} of $C$ are, respectively,
\begin{equation}
    \mb q(C)\triangleq\bigl(q_1(C),\ldots,q_N(C)\bigr),
\label{eq:query-length-vector}
\end{equation}
and
\begin{equation}
Q_{\mathrm{avg}}(C)\triangleq\sum_{i=1}^N p_iq_i(C).
\label{eq:qavg}
\end{equation}
\end{definition}

The case $k=0$ in~\eqref{eq:query-def} is allowed and corresponds to the empty prefix. Thus
$q_i(C)=0$ when the length of $\mb c_i$ is determined before any bit is read, for example when all
codewords in the codebook have the same length. When the code is clear, we write $q_i$ for $q_i(C)$.
For a prefix tree $T$ representing $C$, we use the equivalent notation
$\mb q(T)=\mb q(C)$ and $Q_{\mathrm{avg}}(T)=Q_{\mathrm{avg}}(C)$.

For the codebook in Example~\ref{ex:random-access-boundary}, the four prefixes
\[
00,\quad 10,\quad 01,\quad 11
\]
determine the codeword lengths: the prefixes $00$ and $10$ determine length $2$, while $01$ and $11$
determine length $3$.  Hence
\[
\mb q(C)=(2,2,2,2,2,2),
\]
and
\[
Q_{\mathrm{avg}}(C)=\sum_{i=1}^6p_iq_i(C)=2.
\]
Thus $q_i$ measures the leading-bit cost for determining the current codeword length, and hence for
identifying the boundary of the current codeword when the decoder is positioned at its beginning.

With this access metric in place, the rest of the paper investigates how to reduce $Q_{\mathrm{avg}}(C)$ while
preserving optimality in average codeword length. For a given probability vector $\mb p$, Section~III fixes
an optimal codeword-length distribution $\mb n$ and optimizes over the optimal prefix codes that induce it.
Section~IV then extends the optimization to the entire class of optimal prefix codes for the same $\mb p$.

\section{Fixed-Distribution Query-Length Optimization}
\label{sec:huffman-min-query}

This section fixes a probability vector $\mb p$ and an optimal codeword-length distribution
$\mb n\in\mathcal N_{\mathrm{opt}}$. By the probability-ordering property established in Section~II,
all optimal prefix codes that induce $\mb n$ have the same symbol-to-codeword-length assignment up to
permutations of equal-probability symbols. We therefore optimize only the prefix-tree topology in order
to reduce the average query length.

\subsection{Problem Statement}
\label{subsec:prob1}

We first show why a nontrivial optimization problem remains after $\mb p$ and $\mb n$ are fixed.

\begin{example}[Fixed distribution with different tree realizations]
\label{ex:prob1-fixed-topology}
Continuing Example~\ref{ex:huffman-running-example}, the trees $T_a$ and $T_b$ in
Fig.~\ref{fig:three-prefix-trees-new-example} have the same optimal codeword-length distribution
\begin{equation}
    n_2=2,\qquad n_3=4.
\label{eq:example-codeword-lengths}
\end{equation}
Under the standing probability order, this distribution corresponds to the assignment
\begin{equation}
    \bm{\ell}=(2,2,3,3,3,3).
\label{eq:example-fixed-assignment}
\end{equation}
For the probability vector in Example~\ref{ex:huffman-running-example}, the average codeword length is
\begin{equation}
    L_{\mathrm{avg}}
    =2(p_1+p_2)+3(p_3+p_4+p_5+p_6)
    =2.4.
\label{eq:example-L-fixed}
\end{equation}
The realization $T_a$ is the codebook used in Example~\ref{ex:random-access-boundary}. The
calculation after Definition~\ref{def:query} gives
\begin{equation}
    \mb q(T_a)=(2,2,2,2,2,2),
    \qquad
    Q_{\mathrm{avg}}(T_a)=2.
\label{eq:Ta-query}
\end{equation}
For $T_b$, the first bit separates the two depth-$2$ codewords from the four depth-$3$ codewords.
Hence
\begin{equation}
    \mb q(T_b)=(1,1,1,1,1,1),
    \qquad
    Q_{\mathrm{avg}}(T_b)=1.
\label{eq:Tb-query}
\end{equation}
Thus the same pair $(\mb p,\mb n)$ can have different average query lengths, depending on the
prefix-tree topology.
\end{example}

For a prescribed $\mb n\in\mathcal N_{\mathrm{opt}}$, every code
$C\in\mathcal C_{\mathrm{pre}}^{\mathrm{opt}}(\mb p)$ satisfying $\mb n(C)=\mb n$ assigns the
probabilities to depth layers in the same nonincreasing order, apart from cost-neutral permutations of
equal probabilities. Hence all such codes have the same average codeword length
\begin{equation}
    L_{\mathrm{avg}}(C)
    =
    \sum_{j:n_j>0}
    j\sum_{i=\sum_{r<j}n_r+1}^{\sum_{r\le j}n_r}p_i,
\label{eq:fixed-assignment-Lavg}
\end{equation}
and only the query lengths induced by the tree topology can change.

\begin{problem}[Fixed-Distribution Query-Length Optimization]
\label{prob:fixed_lengths}
Given the probability vector $\mb p$ and a prescribed optimal codeword-length distribution
$\mb n\in\mathcal N_{\mathrm{opt}}$, construct a prefix code $C^\star$ satisfying
$C^\star\in\mathcal C_{\mathrm{pre}}^{\mathrm{opt}}(\mb p)$, $\mb n(C^\star)=\mb n$, and
\begin{equation}
    Q_{\mathrm{avg}}(C^\star)
    =
    \min_{\substack{
        C\in\mathcal C_{\mathrm{pre}}^{\mathrm{opt}}(\mb p)\\
        \mb n(C)=\mb n
    }}
    Q_{\mathrm{avg}}(C).
\label{eq:prob1_obj}
\end{equation}
\end{problem}

Problem~\ref{prob:fixed_lengths} uses $\mb n$ as the primary descriptor. Restricting the feasible
class to optimal prefix codes with $\mb n(C)=\mb n$ fixes the symbol-to-codeword-length assignment
up to permutations of equal-probability symbols. The average codeword length therefore remains
unchanged, and only $Q_{\mathrm{avg}}(C)$ is optimized.

The next subsection introduces the unified query-cost function and states the main result.
Sections~III-C and III-D then prove its converse and achievability parts, respectively.

\subsection{Main Result}
\label{subsec:fixed-assignment-main-result}

To state the main result, we first introduce a query-cost function used for both global and
layerwise calculations. Let
\[
    \mb a=(a_1,\ldots,a_M),
    \qquad
    a_1\ge a_2\ge\cdots\ge a_M>0,
\]
and let $\mb b=(b_0,b_1,\ldots)$ be a finitely supported vector of nonnegative integers satisfying
$\|\mb b\|_1=M$. For a nonnegative integer $x$, let $\beta_m(x)\in\{0,1\}$ denote its $m$-th
binary digit. Define the depth offset
\begin{equation}
    B_d(\mb b)
    \triangleq
    \sum_{r=0}^{d-1}b_r,
    \qquad d\ge0,
\label{eq:depth-offset}
\end{equation}
where the empty sum is zero, and define the dyadic-block offset
\begin{equation}
    R_m(x)
    \triangleq
    \sum_{h=m+1}^{\infty}\beta_h(x)2^h.
\label{eq:dyadic-block-offset}
\end{equation}

\begin{definition}[Query-Cost Function]
\label{def:query-cost-function}
For $\mb a$ and $\mb b$ as above, define
\begin{equation}
\begin{aligned}
    Q(\mb a,\mb b)
    \triangleq
    \sum_{d\ge0}
    \sum_{m:\beta_m(b_d)=1}
    (d-m)
    \sum_{k=1}^{2^m}
    a_{B_d(\mb b)+R_m(b_d)+k}.
\end{aligned}
\label{eq:query-cost-function}
\end{equation}
\end{definition}

When $\mb a$ is a nonincreasing leaf-weight vector and $b_d$ is the number of leaves at depth $d$,
$B_d(\mb b)$ skips the weights associated with shallower depths, whereas $R_m(b_d)$ skips the
dyadic blocks larger than $2^m$ within depth $d$. Hence the innermost sum selects the $2^m$ weights
assigned to a height-$m$ perfect subtree. Since such a subtree has query-length coefficient $d-m$,
$Q(\mb a,\mb b)$ aggregates the minimum layerwise weighted query costs induced by the dyadic
decomposition of the leaf counts. Theorem~\ref{thm:fixed-assignment-optimum} below shows that, when
$\mb a=\mb p$ and $\mb b=\mb n$, with $\mb n$ a prescribed optimal codeword-length distribution
for $\mb p$, $Q(\mb p,\mb n)$ equals the minimum attainable average query length over all feasible
prefix-tree realizations inducing $\mb n$.

In this section, the inputs are a probability vector and a codeword-length distribution. For the fixed
distribution $\mb n$, abbreviate $B_j(\mb n)$ as
\begin{equation}
    B_j
    \triangleq
    B_j(\mb n)
    =
    \sum_{r=0}^{j-1}n_r.
\label{eq:depth-layer-start-index}
\end{equation}
For every nonempty depth $j$, define
\begin{equation}
    S_j
    \triangleq
    \left\{B_j+1,\ldots,B_j+n_j\right\},
\label{eq:depth-layer-def}
\end{equation}
and the corresponding local probability vector
\begin{equation}
    \mb p^{(j)}
    \triangleq
    \left(
       p_{B_j+1},\ldots,
       p_{B_j+n_j}
    \right),
\label{eq:local-layer-probability-vector}
\end{equation}
and the local leaf-depth distribution $\mb n^{(j)}=(n_d^{(j)})_{d\ge0}$, where
\begin{equation}
    n_d^{(j)}
    \triangleq
    \begin{cases}
       n_j, & d=j,\\
       0, & d\ne j.
    \end{cases}
\label{eq:local-layer-depth-distribution}
\end{equation}
Directly from Definition~\ref{def:query-cost-function},
\begin{equation}
    Q(\mb p,\mb n)
    =
    \sum_{j:n_j>0}Q\bigl(\mb p^{(j)},\mb n^{(j)}\bigr).
\label{eq:query-cost-layer-decomposition}
\end{equation}
\begin{theorem}[Fixed-Distribution Optimum, Construction, and Complexity]
\label{thm:fixed-assignment-optimum}
Let $\mb p$ be ordered as in~\eqref{eq:prob-ordering}, and let
$\mb n\in\mathcal N_{\mathrm{opt}}$ be a prescribed optimal codeword-length distribution for $\mb p$.
Then
\begin{equation}
    \min_{\substack{C\in\mathcal C_{\mathrm{pre}}^{\mathrm{opt}}(\mb p)\\
                     \mb n(C)=\mb n}}
    Q_{\mathrm{avg}}(C)
    =Q(\mb p,\mb n)
    =\sum_{j:n_j>0}Q\bigl(\mb p^{(j)},\mb n^{(j)}\bigr).
\label{eq:global-fixed-assignment-optimum}
\end{equation}
Moreover, there exists an $O(N)$-time construction that attains this bound and
produces a code $C^\star$ satisfying
$C^\star\in\mathcal C_{\mathrm{pre}}^{\mathrm{opt}}(\mb p)$ and
$\mb n(C^\star)=\mb n$.
\end{theorem}

We remark that the $O(N)$ bound applies when the standing probability order or
a symbol-to-codeword-length assignment is available. In the latter case, as
when refining an existing Huffman code, counting sort by codeword length and
successive linear-time selection within each length class give $O(N)$ total
preprocessing. If only the codeword-length distribution $\mb n$ and unsorted
probabilities are given, establishing the standing order requires
$O(N\log N)$ time in general.

For Example~\ref{ex:prob1-fixed-topology}, Theorem~\ref{thm:fixed-assignment-optimum} gives
\begin{align}
    Q(\mb p,\mb n)
    &=
    (2-1)(p_1+p_2)
    +(3-2)(p_3+p_4+p_5+p_6) \notag\\
    &=
    \sum_{i=1}^6 p_i
    =
    1.
\label{eq:example-fixed-Qmin-value}
\end{align}
Consequently,
\[
    Q_{\mathrm{avg}}(T_a)=2>Q(\mb p,\mb n)=1,
    \qquad
    Q_{\mathrm{avg}}(T_b)=Q(\mb p,\mb n)=1.
\]
Thus $T_a$ is not fixed-distribution optimal, whereas $T_b$ attains the minimum.

The remainder of this section proves Theorem~\ref{thm:fixed-assignment-optimum}. We first derive the
converse bound and then establish achievability through an explicit construction.

\subsection{Converse}
\label{subsec:query-perfect-subtrees}
\label{subsec:layerwise-global}
\label{subsec:layerwise-optimal-decomposition}

We first establish the connection between query length and maximal perfect subtrees. For a node $v$
in a full binary prefix tree, let $\mathcal T(v)$ denote the descendant subtree rooted at $v$, whose leaves
are codeword leaves. We call $\mathcal T(v)$ a \emph{perfect binary subtree}, or simply a \emph{perfect
subtree}, if all its codeword leaves have the same absolute depth. If these leaves are at depth $j$ and $v$ is at depth $r$, then the height of
the perfect subtree is $j-r$, and it contains $2^{j-r}$ leaves.

For a leaf $a$, a perfect subtree containing $a$ is called \emph{maximal} if there is no strict
ancestor $u$ of its root such that $\mathcal T(u)$ is also a perfect subtree containing $a$. For the
leaf corresponding to $\mb c_i$, let $v_i(k)$ be the node reached after reading the first $k$ bits
of $\mb c_i$, and let $\mathcal T_i(k)$ be the descendant subtree rooted at $v_i(k)$.

\begin{lemma}[Query Length and Maximal Perfect Subtree]
\label{lem:query-char}
For each codeword $\mb c_i$, the subtree $\mathcal T_i(q_i(C))$ is the maximal perfect subtree
containing the leaf corresponding to $\mb c_i$. Equivalently, $q_i(C)$ is the root depth of this
maximal perfect subtree.
\end{lemma}

\begin{IEEEproof}
For a fixed $k$, the codewords sharing the prefix
$\operatorname{pref}(\mb c_i,k)$ are exactly the leaves of $\mathcal T_i(k)$. By
Definition~\ref{def:query}, $q_i(C)$ is the smallest $k$ such that all these leaves have codeword
length $\ell_i$. In a full prefix tree, this condition is equivalent to $\mathcal T_i(k)$ being a
perfect subtree whose leaves all have absolute depth $\ell_i$. Thus $\mathcal T_i(q_i(C))$ is perfect.
Moreover, the minimality of $q_i(C)$ means that no strict ancestor of $v_i(q_i(C))$ roots a perfect
subtree containing the same leaf. Hence $\mathcal T_i(q_i(C))$ is the maximal perfect subtree
containing the leaf corresponding to $\mb c_i$.
\end{IEEEproof}

Consequently, if this maximal perfect subtree has leaf depth $j$ and height $m$, then its root depth
is $j-m$. Every leaf in this perfect subtree has query length
\begin{equation}
    q_i(C)=j-m,
\label{eq:query-height-relation}
\end{equation}
and the subtree contains $2^m$ leaves. Thus reducing query length is equivalent to grouping leaves
of the same depth into large perfect subtrees whose roots are as close to the global root as possible.

For Example~\ref{ex:prob1-fixed-topology}, the two depth-$2$ leaves in
Fig.~\ref{fig:three-prefix-trees-new-example}(b) form a height-$1$ perfect subtree rooted at depth $1$,
and the four depth-$3$ leaves form a height-$2$ perfect subtree also rooted at depth $1$. By
Lemma~\ref{lem:query-char}, both groups have query length $1$. In contrast, in
Fig.~\ref{fig:three-prefix-trees-new-example}(a), the depth-$3$ leaves are split into two height-$1$
perfect subtrees rooted at depth $2$, so those leaves have query length $2$.

We now decompose the fixed-distribution objective by code length. For a concrete feasible code $C$,
the contribution of depth layer $j$ is
\begin{equation}
    Q_j(C)
    \triangleq
    \sum_{i\in S_j}p_iq_i(C).
\label{eq:qj}
\end{equation}
Then
\begin{equation}
    Q_{\mathrm{avg}}(C)
    =
    \sum_{j:n_j>0}Q_j(C).
\label{eq:qavg-layer-decomp}
\end{equation}

We first solve the optimization problem within a single depth layer and then use the resulting
layerwise values to derive a converse bound. Fix a depth $j$ with $n_j>0$ and recall the set $S_j$
from~\eqref{eq:depth-layer-def}.
By Lemma~\ref{lem:query-char}, each leaf of depth $j$ belongs to a maximal perfect subtree. If the
corresponding maximal perfect subtree has height $m$, then it contains $2^m$ depth-$j$ leaves and
assigns query length $j-m$ to all of its leaves.

At this point, we ignore how perfect subtrees from different depth layers are placed together in one
global tree. A tree realization partitions $S_j$ into blocks, where each block consists of the indices
of the leaves in one maximal perfect subtree. If the perfect subtree corresponding to a block
$A\subseteq S_j$ has height $h(A)$, then
\[
    |A|=2^{h(A)}
\]
and each symbol in $A$ has query length $j-h(A)$. Hence the contribution of this depth layer is
\begin{equation}
    \sum_A (j-h(A))\sum_{i\in A}p_i,
\label{eq:block-decomposition-cost}
\end{equation}
where the sum is over all blocks in the layer. Each global tree induces such a block decomposition, so
minimizing over all block decompositions gives a lower bound on the contribution $Q_j(C)$ of any
global tree.

The first simplification is that an optimal block decomposition never needs two blocks of the same
height.

\begin{lemma}[Uniqueness of Heights in an Optimal Depth-$j$ Layer]
\label{lem:unique-heights}
Fix a depth $j$. In an optimal block decomposition of $S_j$, no two blocks have the same height.
\end{lemma}

\begin{IEEEproof}
Suppose that a block decomposition contains two blocks $A_1$ and $A_2$ with the same height $m<j$.
Each block contains $2^m$ leaves, and all symbols in these two blocks have query length $j-m$.
Replace these two blocks by one block $A_1\cup A_2$ of height $m+1$. This replacement is locally
feasible because
\[
    |A_1\cup A_2|=2^m+2^m=2^{m+1},
\]
and $m+1\le j$. The cost of the symbols in $A_1\cup A_2$ is reduced from
\[
    (j-m)\sum_{i\in A_1\cup A_2}p_i
\]
to
\[
    (j-m-1)\sum_{i\in A_1\cup A_2}p_i.
\]
Since all source probabilities are positive, the local cost strictly decreases. This contradicts
optimality.

It remains to consider $m=j$. A height-$j$ block at leaf depth $j$ contains $2^j$ leaves. Since a
prefix tree can have at most $2^j$ leaves at depth $j$, there cannot be two such blocks. Hence each
height appears at most once in an optimal block decomposition.
\end{IEEEproof}

Lemma~\ref{lem:unique-heights} implies that the perfect-subtree heights in an optimal decomposition
are determined by the binary expansion of $n_j$. The remaining question is which symbols should be
assigned to the larger subtrees. Since a larger subtree height gives a smaller query length, the larger
probabilities should be assigned to the larger heights.

\begin{lemma}[Layerwise Optimal Decomposition]
\label{lem:local-Qj}
Fix a depth $j$. An optimal block decomposition of the depth-$j$ layer uses exactly one block of
height $m$ for each $m$ satisfying $\beta_m(n_j)=1$, and no block of any other height. With
$\mb p^{(j)}$, $\mb n^{(j)}$, $B_j$, and $R_m(\cdot)$ as defined in Sec \ref{subsec:fixed-assignment-main-result},
the minimum
possible contribution of this layer is
\begin{equation}
    Q\bigl(\mb p^{(j)},\mb n^{(j)}\bigr)
    =
    \sum_{m:\beta_m(n_j)=1}(j-m)
    \sum_{k=1}^{2^m}p_{B_j+R_m(n_j)+k}.
\label{eq:local-min}
\end{equation}
\end{lemma}

\begin{IEEEproof}
By Lemma~\ref{lem:unique-heights}, an optimal block decomposition contains at most one block of each
height. Since a height-$m$ block contains $2^m$ leaves, the set of heights used in an optimal
decomposition must represent $n_j$ as a sum of distinct powers of two. By uniqueness of the dyadic
expansion, these heights are exactly those $m$ for which $\beta_m(n_j)=1$.

It remains to assign the probabilities in $\mb p^{(j)}$ to these subtree heights. A height-$m$
perfect subtree has query-length coefficient $j-m$, so larger heights have smaller coefficients and must
receive the larger probabilities. Since $R_m(n_j)$ is the total size of the active dyadic blocks larger
than $2^m$, the height-$m$ block receives
$p_{B_j+R_m(n_j)+1},\ldots,p_{B_j+R_m(n_j)+2^m}$. Substitution gives
\eqref{eq:local-min}.

\end{IEEEproof}

For the distribution in Example~\ref{ex:prob1-fixed-topology}, $n_2=2=2^1$ and $n_3=4=2^2$.
Lemma~\ref{lem:local-Qj} therefore prescribes one height-$1$ perfect subtree at leaf depth $2$ and
one height-$2$ perfect subtree at leaf depth $3$. This is exactly the layerwise structure of
Fig.~\ref{fig:three-prefix-trees-new-example}(b). In contrast,
Fig.~\ref{fig:three-prefix-trees-new-example}(a) separates the two depth-$2$ leaves and splits the
four depth-$3$ leaves into two smaller height-$1$ perfect subtrees, and hence does not attain the
layerwise optimum.

Every feasible prefix tree induces a block decomposition in each depth layer. The layerwise minima in
Lemma~\ref{lem:local-Qj}, together with~\eqref{eq:query-cost-layer-decomposition}, yield the following
converse bound.

\begin{lemma}
\label{lem:fixed-assignment-converse}
Let $\mb p$ and $\mb n\in\mathcal N_{\mathrm{opt}}$ be prescribed. Every code
$C\in\mathcal C_{\mathrm{pre}}^{\mathrm{opt}}(\mb p)$ satisfying $\mb n(C)=\mb n$ obeys
\begin{equation}
    Q_{\mathrm{avg}}(C)
    \ge
    \sum_{j:n_j>0}
    Q\bigl(\mb p^{(j)},\mb n^{(j)}\bigr)
    =
    Q(\mb p,\mb n).
\label{eq:fixed-assignment-converse}
\end{equation}
\end{lemma}

\begin{IEEEproof}
Consider any code $C\in\mathcal C_{\mathrm{pre}}^{\mathrm{opt}}(\mb p)$ satisfying
$\mb n(C)=\mb n$. For each depth $j$, the maximal perfect subtrees at leaf depth $j$ induce a
feasible block decomposition. By
Lemma~\ref{lem:local-Qj},
\[
    Q_j(C)\ge Q\bigl(\mb p^{(j)},\mb n^{(j)}\bigr).
\]
Summing over all nonempty depths and using~\eqref{eq:query-cost-layer-decomposition} gives
\[
    Q_{\mathrm{avg}}(C)
    =\sum_{j:n_j>0}Q_j(C)
    \ge\sum_{j:n_j>0}Q\bigl(\mb p^{(j)},\mb n^{(j)}\bigr)
    =Q(\mb p,\mb n).
\]
This proves the converse part of Theorem~\ref{thm:fixed-assignment-optimum}.
\end{IEEEproof}

\subsection{Achievability}
\label{subsec:fixed-construction-complexity}
\label{subsec:fixed-assignment-construction}

The converse bound does not yet show that the layerwise-optimal perfect binary subtrees can be
realized simultaneously in one prefix tree. The following lemma gives the required simultaneous
embedding.

\begin{lemma}[Simultaneous Embedding of Perfect Binary Subtrees]
\label{lem:perfect-subtree-embedding}
Consider a multiset $\mathcal R$ of requests. A request $(j,m)\in\mathcal R$ specifies a perfect binary
subtree of height $m$ whose leaves have absolute depth $j$, and hence whose root must be placed at depth
$j-m$. If
\begin{equation}
    \sum_{(j,m)\in\mathcal R}2^{-(j-m)}=1,
\label{eq:subtree-root-kraft}
\end{equation}
then there exists a prefix tree that simultaneously realizes every request in $\mathcal R$. In particular,
for each $(j,m)\in\mathcal R$, the resulting tree contains a perfect binary subtree of height $m$ rooted
at depth $j-m$, with all its leaves at depth $j$.
\end{lemma}

\begin{IEEEproof}
For each $d\ge0$, let $c_d$ be the number of requests whose required root depth is $d$, and let
$D_{\max}$ be the largest such depth. We first construct an auxiliary binary prefix tree whose leaves
occur at exactly these required depths. Start with the global root as the only available node at depth
zero. At depth $d$, designate $c_d$ of the currently available nodes as leaves, one for each request
requiring root depth $d$, and expand every remaining available node into its two children. These children
form the available nodes at depth $d+1$.

To see that this procedure is well defined, let $A_d$ denote the number of available nodes before depth
$d$ is processed. The construction gives
\[
    A_0=1,
    \qquad
    A_{d+1}=2(A_d-c_d),
\]
and hence
\[
    A_d=2^d\left(1-\sum_{r=0}^{d-1}c_r2^{-r}\right).
\]
Because the terms in~\eqref{eq:subtree-root-kraft} are nonnegative and their total is one,
$c_d\le A_d$ at every depth. Moreover, after depth $D_{\max}$ is processed, no available nodes remain.
Thus the procedure constructs a full auxiliary prefix tree with one leaf for each request, placed at its
required root depth.

For the auxiliary leaf associated with $(j,m)$, attach a perfect binary subtree of height $m$, using that
leaf as the root of the attached subtree. Every new leaf then has absolute depth
\[
    (j-m)+m=j.
\]
The attached subtrees are rooted at distinct leaves of the auxiliary tree, so they are mutually disjoint
and prefix-freeness is preserved. Therefore the resulting prefix tree simultaneously realizes all
requests in $\mathcal R$.
\end{IEEEproof}
We now combine this embedding result with the layerwise decomposition to obtain an explicit
fixed-distribution construction.

\begin{construction}[Minimum-Query Tree for a Prescribed Codeword-Length Distribution]
\label{construction:global}
Given the probability vector $\mb p$ and a prescribed optimal codeword-length distribution
$\mb n\in\mathcal N_{\mathrm{opt}}$, construct a prefix tree as follows.
\begin{enumerate}
\item For each nonempty depth $j$, form the contiguous probability-ordered index set $S_j$ in
\eqref{eq:depth-layer-def}.

\item For each nonempty depth $j$ and each $m$ satisfying $\beta_m(n_j)=1$, specify one perfect
binary subtree of height $m$ whose leaves are required to have absolute depth $j$. Its root must
therefore be placed at depth $j-m$.

\item For each depth $j$, assign symbols in $S_j$ to the specified subtrees in decreasing order of
subtree height. More precisely, for each $m$ with $\beta_m(n_j)=1$, assign the symbols $s_i$ satisfying
$B_j+R_m(n_j)+1\le i\le B_j+R_m(n_j)+2^m$ to the specified height-$m$ subtree.

\item Collect one request $(j,m)$ for each specified subtree. Construct the auxiliary prefix tree as in
the proof of Lemma~\ref{lem:perfect-subtree-embedding}: process the required root depths from shallow
to deep, designate one available node for each request at the current depth, and expand every remaining
available node into two children. For the auxiliary leaf associated with $(j,m)$, attach the specified
height-$m$ perfect binary subtree and place the assigned symbols on its $2^m$ leaves.
\end{enumerate}
\end{construction}

Step~4 is feasible because the required root depths satisfy
\begin{align}
\sum_{j:n_j>0}
  \sum_{m:\beta_m(n_j)=1}2^{-(j-m)}
&=
  \sum_{j:n_j>0}2^{-j}
  \sum_{m:\beta_m(n_j)=1}2^m \notag\\
&=
  \sum_{j:n_j>0}n_j2^{-j}
  =1.
\label{eq:construction-root-depth-kraft}
\end{align}
Therefore Lemma~\ref{lem:perfect-subtree-embedding} applies.

\begin{example}
\label{ex:construction-six-symbol}
Continuing Example~\ref{ex:prob1-fixed-topology}, consider again the distribution
$n_2=2$ and $n_3=4$. Under the standing probability order, the corresponding assignment is
$(2,2,3,3,3,3)$. The nonempty depth layers are
\[
    S_2=\{1,2\},
    \qquad
    S_3=\{3,4,5,6\},
\]
and their dyadic decompositions are
\[
    n_2=2=2^1,
    \qquad
    n_3=4=2^2.
\]
Construction~\ref{construction:global} therefore specifies one height-$1$ perfect binary subtree whose
leaves have absolute depth $2$, and one height-$2$ perfect binary subtree whose leaves have absolute
depth $3$. The required root depths are
\[
    2-1=1,
    \qquad
    3-2=1.
\]
Their Kraft sum is
\begin{equation}
    2^{-(2-1)}+2^{-(3-2)}=2^{-1}+2^{-1}=1.
\label{eq:example-subtree-root-kraft}
\end{equation}
Thus the roots of the two prescribed perfect binary subtrees can be placed at depth $1$, namely as the
two children of the global root. Attaching the height-$1$ and height-$2$ perfect binary subtrees then
produces the required leaves at depths $2$ and $3$, respectively. This gives the topology in
Fig.~\ref{fig:three-prefix-trees-new-example}(b), up to exchanging left and right children.
\end{example}

\begin{lemma}[Achievability and Linear-Time Complexity of Construction~\ref{construction:global}]
\label{lem:fixed-assignment-achievability}
Construction~\ref{construction:global} produces a prefix code
$C^\star\in\mathcal C_{\mathrm{pre}}^{\mathrm{opt}}(\mb p)$ satisfying
$\mb n(C^\star)=\mb n$ and
\begin{equation}
    Q_{\mathrm{avg}}(C^\star)
    =
    Q(\mb p,\mb n)
    =
    \sum_{j:n_j>0}Q\bigl(\mb p^{(j)},\mb n^{(j)}\bigr).
\label{eq:fixed-assignment-achievability}
\end{equation}
Moreover, under the standing order in~\eqref{eq:prob-ordering}, both the value and
the attaining prefix tree can be obtained in $O(N)$ time.
\end{lemma}

\begin{IEEEproof}
By Lemma~\ref{lem:local-Qj}, Steps~1--3 assign to every specified height-$m$ perfect subtree the
consecutive probability block appearing in~\eqref{eq:local-min}.
By~\eqref{eq:construction-root-depth-kraft} and
Lemma~\ref{lem:perfect-subtree-embedding}, all specified perfect binary subtrees can be embedded
simultaneously.
Attaching the height-$m$ perfect binary subtree at required root depth $j-m$ places every symbol
assigned to that subtree at depth $j$. Hence $\mb n(C^\star)=\mb n$. The construction also preserves
the probability-ordered symbol-to-codeword-length assignment induced by $\mb n$. Since
$\mb n\in\mathcal N_{\mathrm{opt}}$, the resulting code $C^\star$ is optimal in average codeword length.

Once the prefix ending at the root of a specified height-$m$ subtree has been read, all codeword leaves
sharing that prefix have the same absolute depth $j$. The codeword length is therefore determined at
that point, so every symbol assigned to this subtree has query length at most $j-m$.
Equation~\eqref{eq:local-min} consequently gives

\[
    Q_{\mathrm{avg}}(C^\star)
    \le
    Q(\mb p,\mb n).
\]
Lemma~\ref{lem:fixed-assignment-converse} gives the reverse inequality, so equality holds.

For the complexity, one scan forms all sets $S_j$, and each symbol is assigned exactly once. Let $c_d$
denote the number of specified subtrees whose required root depth is $d$. The depths lie in
$\{0,\ldots,N-1\}$, so all counts $c_d$ can be accumulated in $O(N)$ time. Starting from the root,
process these depths from shallow to deep: at depth $d$, designate $c_d$ currently available nodes as
the attachment points and expand each remaining available node into two children. Each internal node of
the auxiliary tree is expanded once. If $M$ subtrees are specified, the auxiliary full binary tree has
$M$ leaves and $M-1$ internal nodes, where $M\le N$. Hence this construction takes $O(N)$ time.
Finally, the specified perfect binary subtrees contain a total of
$\sum_j n_j=N$ codeword leaves, so attaching and labeling all of them also takes $O(N)$ time. The
overall time complexity is therefore $O(N)$.
\end{IEEEproof}

Together with the converse established in Section~III-C, this completes the proof of
Theorem~\ref{thm:fixed-assignment-optimum}. Thus, for every prescribed optimal codeword-length
distribution $\mb n\in\mathcal N_{\mathrm{opt}}$, both the optimum value $Q(\mb p,\mb n)$ and an
attaining prefix tree can be obtained in linear time. Section~IV uses this result as an evaluation
subroutine when comparing different optimal codeword-length distributions.

\section{Query-Length Minimization over Optimal Prefix Codes}
\label{sec:optimal-prefix-code-selection}
\label{sec:optimal-huffman-selection}

This section considers query-length optimization over the entire class of
optimal prefix codes. Unlike Section~\ref{sec:huffman-min-query}, the
codeword-length distribution is no longer fixed. Both the distribution
and its probability-ordered prefix-tree realization may vary, subject to preserving optimality in
average codeword length. Our objective is to construct an optimal prefix code
with the smallest attainable average query length.

\subsection{Problem Statement}
\label{subsec:prob2}

We first show that solving the fixed-distribution problem for one prescribed optimal codeword-length
distribution does not necessarily solve the global problem.

\begin{example}[Optimal distributions with different fixed-distribution optima]
\label{ex:prob2-candidate-selection}
\label{ex:distribution-level-selection}
Continuing Example~\ref{ex:huffman-running-example}, the trees $T_b$ and $T_c$ in
Fig.~\ref{fig:three-prefix-trees-new-example} are both optimal prefix trees, but they induce different
optimal codeword-length distributions.

The tree $T_b$ induces $\mb n^{(b)}$ with
\begin{equation}
    n_2^{(b)}=2,\qquad n_3^{(b)}=4,
\label{eq:example-first-assignment-prob2}
\end{equation}
Under the standing probability order, $\mb n^{(b)}$ corresponds to the assignment $(2,2,3,3,3,3)$. By
Theorem~\ref{thm:fixed-assignment-optimum},
\begin{equation}
    Q(\mb p,\mb n^{(b)})=1,
\label{eq:example-first-fixed-optimum-prob2}
\end{equation}
and this value is attained by $T_b$.

The tree $T_c$ induces another optimal distribution $\mb n^{(c)}$ with
\begin{equation}
    n_2^{(c)}=3,\qquad n_3^{(c)}=1,\qquad n_4^{(c)}=2,
\label{eq:example-second-assignment}
\end{equation}
Under the standing probability order, $\mb n^{(c)}$ corresponds to the assignment $(2,2,2,3,4,4)$. This assignment has the same optimal
average codeword length:
\[
    L_{\mathrm{avg}}
    =2(0.35+0.25+0.15)+3(0.1)+4(0.075+0.075)
    =2.4.
\]
However, Theorem~\ref{thm:fixed-assignment-optimum} gives
\begin{align}
    Q(\mb p,\mb n^{(c)})
    &=0.35+0.25+2(0.15)+3(0.1) \notag\\
    &\quad+3(0.075+0.075)
    =1.65.
\label{eq:example-second-fixed-optimum-prob2}
\end{align}
Thus, although both distributions are optimal in average codeword length,
\begin{equation}
    Q(\mb p,\mb n^{(b)})<Q(\mb p,\mb n^{(c)}).
\label{eq:different-fixed-assignment-optima}
\end{equation}
Therefore, optimizing the tree topology for one selected optimal distribution does not necessarily
minimize the average query length over the entire class of optimal prefix codes.
\end{example}

Example~\ref{ex:prob2-candidate-selection} shows that
Problem~\ref{prob:fixed_lengths} addresses only the tree realizations associated with one prescribed optimal distribution. To obtain the smallest possible average query
length over all optimal prefix codes, the optimal distribution itself must also be allowed to vary.

\begin{problem}[Minimum Query Length Among Optimal Prefix Codes]
\label{prob:huffman_select}
{Given the probability distribution $\mb p$, construct a prefix code
$C^\star\in\mathcal C_{\mathrm{pre}}^{\mathrm{opt}}(\mb p)$ such that
\begin{equation}
    Q_{\mathrm{avg}}(C^\star)
    =\min_{C\in\mathcal C_{\mathrm{pre}}^{\mathrm{opt}}(\mb p)}Q_{\mathrm{avg}}(C)
    =\min_{\mb n\in\mathcal N_{\mathrm{opt}}}Q(\mb p,\mb n).
\label{eq:prob2_obj}
\end{equation}}
\end{problem}

Problems~\ref{prob:fixed_lengths} and~\ref{prob:huffman_select} therefore
form two optimization levels. The former fixes an optimal distribution and, through the standing probability order, fixes the symbol-to-codeword-length assignment up to permutations of equal-probability symbols. It then optimizes only the prefix-tree realization. The latter performs an outer selection over all optimal distributions and their realizations. We first give an exact reduced-state
enumeration method and then develop a polynomial-time greedy policy that
follows only one admissible merge path.

\subsection{Reduced-State Enumeration}
\label{subsec:exact-enumeration-pruning}
\label{subsec:optimal-length-distribution-enumeration}

A natural exact approach to Problem~\ref{prob:huffman_select} is to enumerate the distinct members of
$\mathcal N_{\mathrm{opt}}$ defined in~\eqref{eq:optimal-length-distribution-set}. For every $\mb n\in\mathcal N_{\mathrm{opt}}$, the standing probability order determines the
symbol-to-codeword-length assignment up to permutations of equal-probability symbols, and
Construction~\ref{construction:global} computes and attains $Q(\mb p,\mb n)$.

Huffman's theorem~\cite{Huffman1952} and the length-realizability results for
optimal prefix codes~\cite{AbuMostafaMcEliece2000,Manickam2019} yield the
following completeness statement.

\begin{lemma}[Completeness of Huffman-Generated Distributions]
\label{lem:huffman-distribution-completeness}
The set of terminal codeword-length distributions generated by all admissible
Huffman merge sequences is exactly $\mathcal N_{\mathrm{opt}}$. Equivalently,
enumerating all admissible Huffman merge sequences does not miss any optimal
codeword-length distribution.
\end{lemma}

As a result, one Huffman realization of each optimal codeword-length distribution
is sufficient to ensure completeness of the enumeration. The Huffman process
generates the candidate distributions, and
Construction~\ref{construction:global} independently constructs a minimum-query
realization for each candidate.

During the enumeration, retaining the complete topology of a partial component is unnecessary.
Future Huffman admissibility depends only on its weight, whereas the effect of later merges on the
terminal codeword-length distribution depends only on the numbers of leaves at each relative depth. Accordingly, a partial component $U$ is
represented by its \emph{component signature}
\begin{equation}
    \sigma(U)
    \triangleq
    \bigl(w(U),\mb n(U)\bigr),
\label{eq:component-signature}
\end{equation}
where $\mb n(U)$ is the leaf-depth distribution introduced in Section~II.

When two components $U$ and $V$ are merged into a new component $W$, their signatures are updated by
\begin{equation}
\begin{aligned}
    w(W)&=w(U)+w(V),\\
    n_0(W)&=0,\\
    n_{d+1}(W)&=n_d(U)+n_d(V),
    \qquad \forall d\ge0.
\end{aligned}
\label{eq:profile-merge-update}
\end{equation}
Entries outside the stored leaf-depth distribution are interpreted as zero. For $N\ge2$, a terminal component $T$ has
$n_0(T)=0$, and its leaf-depth distribution $\mb n(T)$ is directly the global codeword-length distribution
of the terminal prefix tree.

Recall from Section~\ref{subsec:prefix-codes-trees} that an admissible pair consists of two component
instances whose weights are the two smallest current weights, counting multiplicity. Thus, if the minimum
weight is repeated, any two instances in the minimum-weight group are admissible. If it is unique, the
minimum-weight component is paired with one component from the second-minimum group.

The reduced state of a partial forest $\mathcal F$ is the multiset
\begin{equation}
    \Sigma(\mathcal F)
    \triangleq
    \left\{
       \sigma(U):U\in\mathcal F
    \right\},
\label{eq:reduced-state-signature}
\end{equation}
including multiplicities. Source labels, internal left--right topology, and
merge history are omitted. These data affect neither future admissibility nor
the update in~\eqref{eq:profile-merge-update}. Hence two forests with the same
reduced state have the same possible successor reduced states and the same set
of terminal codeword-length distributions.

{The detailed enumeration procedure is given in
Algorithm~\ref{alg:pruned-optimal-length-distributions}. For each $r$, the hash set $\mathcal A_r$
stores one copy of every distinct reduced state with $r$ current components. Starting from
$\mathcal A_N$, the algorithm expands each state through all admissible merges and inserts the distinct
successors into $\mathcal A_{r-1}$. Every generated transition is admissible, and equal reduced states
have identical admissible successor sets, so hash-based deduplication removes only equivalent merge
histories. The terminal vectors $\mb n(T)$ in $\mathcal A_1$ are read as codeword-length distributions and evaluated by Construction~\ref{construction:global}. Together with Lemma~\ref{lem:huffman-distribution-completeness},
this gives $\mathcal N_{\mathrm{cand}}=\mathcal N_{\mathrm{opt}}$, and the returned tree solves
Problem~\ref{prob:huffman_select} exactly. The general running-time bound is stated in
Theorem~\ref{thm:reduced-state-enumeration-complexity}.}

\begin{algorithm}[!htbp]

\caption{Reduced-State Enumeration of Optimal Codeword-Length Distributions}
\label{alg:huffman-select}
\label{alg:complete-optimal-length-distributions}
\label{alg:huffman-select-pruned}
\label{alg:pruned-optimal-length-distributions}
\begin{algorithmic}[1]

\REQUIRE Probability distribution $\mb p=(p_1,\ldots,p_N)$.
\ENSURE A prefix code solving Problem~\ref{prob:huffman_select}.
\STATE Initialize the singleton forest $\mathcal F_0$ with components
       $(p_i,(1))$, $1\le i\le N$.
\STATE Set $\mathcal A_N\leftarrow\{\Sigma(\mathcal F_0)\}$.
\FOR{$r=N,N-1,\ldots,2$}
    \STATE Initialize an empty hash set $\mathcal A_{r-1}$.
    \FOR{each reduced state $\Sigma(\mathcal F)\in\mathcal A_r$}
        \FOR{each admissible unordered signature pair
              $\{\sigma(U),\sigma(V)\}$ in $\Sigma(\mathcal F)$, respecting multiplicities}
            \STATE Form $\sigma(W)$ using~\eqref{eq:profile-merge-update}.
            \STATE Form $\Sigma(\mathcal F')$ by replacing one copy of
                   $\sigma(U)$ and one copy of $\sigma(V)$ by $\sigma(W)$.
            \STATE Insert $\Sigma(\mathcal F')$ into $\mathcal A_{r-1}$.
        \ENDFOR
    \ENDFOR
\ENDFOR
\STATE Initialize $\mathcal N_{\mathrm{cand}}\leftarrow\varnothing$.
\FOR{each terminal state $\Sigma(\{T\})\in\mathcal A_1$}
    \STATE Insert $\mb n(T)$ into $\mathcal N_{\mathrm{cand}}$.
\ENDFOR
\FOR{each $\mb n\in\mathcal N_{\mathrm{cand}}$}
    \STATE Compute and realize $Q(\mb p,\mb n)$ by Construction~\ref{construction:global}.
\ENDFOR
\STATE \textbf{return} a constructed tree with the smallest value $Q(\mb p,\mb n)$.
\end{algorithmic}
\end{algorithm}

\begin{theorem}[General Complexity of Reduced-State Enumeration]
\label{thm:reduced-state-enumeration-complexity}
The worst-case running time of
Algorithm~\ref{alg:pruned-optimal-length-distributions} is
\begin{equation}
    2^{O(N\log N)}.
\label{eq:reduced-state-N-only-complexity}
\end{equation}
\end{theorem}

\begin{IEEEproof}
See Appendix~\ref{app:reduced-state-general}.
\end{IEEEproof}

A common special case occurs when the initial probabilities are pairwise distinct. The restricted
branching structure in this case gives the sharper bound below.

\begin{theorem}[Complexity of Reduced-State Enumeration for Pairwise-Distinct Initial Probabilities]
\label{thm:distinct-initial-probabilities}
Suppose $p_1,\ldots,p_N$ are pairwise distinct. The running time of
Algorithm~\ref{alg:pruned-optimal-length-distributions} is
$O(N2^N)$.
\end{theorem}

\begin{IEEEproof}
See Appendix~\ref{app:reduced-state-distinct}.
\end{IEEEproof}

\subsection{Probability-Weighted \texorpdfstring{$Q$}{Q}-Increment Greedy Selection}
\label{subsec:scalable-admissible-merge-policies}
\label{subsec:same-profile-first-greedy}
\label{subsec:minimum-structural-cost-greedy}

Reduced-state enumeration is exact but may expand exponentially many nonequivalent states. We
therefore develop a polynomial-time policy that retains one admissible continuation at every branching
state. Unlike reduced-state enumeration, the policy uses the individual leaf probabilities inside each
component to define a probability-weighted local selection metric.

For every current component $U$, recall that $\mb p(U)$ and $\mb n(U)$ denote its leaf-weight
vector and leaf-depth distribution, respectively.
For notational convenience, define
\begin{equation}
    Q(U)
    \triangleq
    Q\bigl(\mb p(U),\mb n(U)\bigr).
\label{eq:component-query-cost-shorthand}
\end{equation}
Hereafter, for any Huffman component $U$, the one-argument notation $Q(U)$ denotes the shorthand in
\eqref{eq:component-query-cost-shorthand}. We use $Q(U)$ as the local evaluation metric because the
leaf-weight vector and leaf-depth distribution retain exactly the individual leaf probabilities and
relative-depth information that determine the component's contribution to the terminal fixed-distribution
objective. Using the single-layer construction in
\eqref{eq:local-layer-probability-vector}--\eqref{eq:local-layer-depth-distribution}, with
$(\mb p,\mb n)$ replaced by $(\mb p(U),\mb n(U))$ and $j$ replaced by $d$, denote the resulting
local vectors by $\mb p^{(d)}(U)$ and $\mb n^{(d)}(U)$. Recall from
\eqref{eq:query-cost-layer-decomposition} that
\begin{equation}
    Q(U)
    =
    \sum_{d:n_d(U)>0}
    Q\bigl(\mb p^{(d)}(U),\mb n^{(d)}(U)\bigr).
\label{eq:component-query-cost-layer-decomposition}
\end{equation}

\begin{definition}[$Q$-Increment]
\label{def:profile-structural-merge-cost}
If merging components $U$ and $V$ produces $W$, define the merge increment
\begin{equation}
    \Delta Q(U,V)
    \triangleq
    Q(W)-Q(U)-Q(V).
\label{eq:probability-weighted-merge-cost}
\end{equation}
\end{definition}

Every singleton component has query cost zero, so the merge increments telescope along any complete
merge sequence. Let $(U_t,V_t)\to W_t$, $1\le t\le N-1$, denote its merges, and let $T$ be the
terminal component. Then
\begin{equation}
    \sum_{t=1}^{N-1}\Delta Q(U_t,V_t)
    =Q(T).
\label{eq:probability-weighted-cost-telescoping}
\end{equation}
If the merge sequence is Huffman-admissible, its terminal component induces an optimal assignment that
is probability ordered up to permutations of equal-probability symbols. Therefore
\begin{equation}
    Q(T)
    =Q\bigl(\mb p,\mb n(T)\bigr).
\label{eq:terminal-local-global-Q}
\end{equation}
Hence $\Delta Q(U,V)$ is the one-step increment of the terminal fixed-distribution objective, although
greedily minimizing this increment does not in general minimize its terminal value.

The greedy policy stores $w(U)$, $\mb n(U)$, $\mb p(U)$, and the query-cost value
$Q(U)$ for each current component.
The vector $\mb n(U)$ is stored explicitly so that components can be grouped by leaf-depth distribution and the depth blocks required by the query-cost function can be identified.

When $U$ and $V$ are merged into $W$, the leaf-weight vector is updated by
\begin{equation}
    \mb p(W)
    =\operatorname{merge}_{\downarrow}\bigl(\mb p(U),\mb p(V)\bigr),
\label{eq:leaf-weight-merge-update}
\end{equation}
where $\operatorname{merge}_{\downarrow}$ denotes the linear-time merge of two nonincreasing vectors.
Equivalently, the induced depth-layer subvectors satisfy
\begin{equation}
\begin{aligned}
    \mb p^{(0)}(W)&=\varnothing,\\
    \mb p^{(d+1)}(W)
    &=\operatorname{merge}_{\downarrow}
      \bigl(\mb p^{(d)}(U),\mb p^{(d)}(V)\bigr),
      \qquad d\ge0.
\end{aligned}
\label{eq:depth-layer-leaf-weight-merge-update}
\end{equation}
The leaf-depth distribution is updated by~\eqref{eq:profile-merge-update}, and $Q(W)$ is computed during the same scan.

\begin{algorithm}[!htbp]

\caption{Probability-Weighted $Q$-Increment Greedy Policy}
\label{alg:pair-cost-greedy-policy}
\label{alg:same-profile-first-greedy}
\label{alg:minimum-structural-cost-greedy}
\begin{algorithmic}[1]

\REQUIRE Probability distribution $\mb p=(p_1,\ldots,p_N)$.
\ENSURE One optimal codeword-length distribution and its minimum-query realization.
\STATE {Initialize the singleton forest $\mathcal F$ with components $U_i$ satisfying
       $w(U_i)=p_i$, $\mb n(U_i)=(1)$,
       $\mb p(U_i)=(p_i)$, and $Q(U_i)=0$, for $1\le i\le N$.}
\WHILE{$\mathcal F$ contains more than one component}
    \STATE Let $\mathcal G_{\min}$ be the minimum-weight group.
    \IF{$|\mathcal G_{\min}|\ge2$}
        \STATE \textbf{Phase 1:} Partition $\mathcal G_{\min}$ into buckets according to identical
               leaf-depth distributions $\mb n(U)$.
        \STATE Pair and merge components within each bucket, and collect the
               unpaired components in a residual set $\mathcal R$.
        \STATE {\textbf{Phase 2:} Arrange the residual components in a fixed deterministic
               order $U_1,\ldots,U_K$.}
        \STATE {Merge $U_{2j-1}$ and $U_{2j}$ for
               $j=1,\ldots,\lfloor K/2\rfloor$.}
    \ELSE
        \STATE Let $U_0$ be the unique minimum-weight component and let
               $\mathcal G_2$ be the second-minimum group.
        \STATE {Evaluate $\Delta Q(U_0,V)$ for every $V\in\mathcal G_2$.}
        \STATE {Choose
               $V^\star=\operatorname*{arg\,min}_{V\in\mathcal G_2}\Delta Q(U_0,V)$.}
        \STATE {Merge $U_0$ and $V^\star$ using
               \eqref{eq:profile-merge-update} and~\eqref{eq:leaf-weight-merge-update}.}
    \ENDIF
\ENDWHILE
\STATE Let $T$ be the terminal component and set $\widehat{\mb n}=\mb n(T)$.
\STATE Apply Construction~\ref{construction:global} to $(\mb p,\widehat{\mb n})$.
\STATE \textbf{return} the resulting prefix code.
\end{algorithmic}
\end{algorithm}

The resulting greedy algorithm is given in
Algorithm~\ref{alg:minimum-structural-cost-greedy}. It follows Huffman's minimum-weight merging
principle at every step: it merges components whose weights are the two smallest current weights,
counting multiplicity. Consequently, the algorithm generates an admissible Huffman merge sequence and
returns an optimal prefix code.

When the minimum weight is unique, Lines~10--13 merge the unique minimum-weight component $U_0$
with a component in the second-minimum group $\mathcal G_2$. Since the merge increment now depends on the
individual leaf probabilities, Line~11 evaluates every admissible partner and Lines~12--13 select and
merge a minimum-increment partner. When the minimum weight is repeated, Lines~4--8 process the
minimum-weight group in two phases. Lines~5--6 first merge as many pairs $(U,V)$ satisfying $\mb n(U)=\mb n(V)$ as possible.
Lines~7--8 then pair the residual components in a fixed deterministic order, without evaluating or
sorting residual pair increments.

The following lemma characterizes the two phases in terms of the unified merge increment. It shows that pairs satisfying $\mb n(U)=\mb n(V)$ have zero increment, whereas all admissible pairs satisfying $\mb n(U)\ne\mb n(V)$ have one common positive increment. Hence Phase~2 can use any fixed pairing without evaluating pair increments.

\begin{lemma}[Minimum-Increment Structure of the Tied-Minimum Branch]
\label{lem:automatic-same-profile-priority}
Suppose the current minimum weight in
Algorithm~\ref{alg:minimum-structural-cost-greedy} is $x$ and occurs at least twice.
Then every pair $(U,V)$ selected in Phase~1 with $\mb n(U)=\mb n(V)$ satisfies
\begin{equation}
    \Delta Q(U,V)=0,
\label{eq:weighted-same-profile-zero-cost}
\end{equation}
whereas every admissible pair $(U,V)$ with $\mb n(U)\ne\mb n(V)$ satisfies
\begin{equation}
    \Delta Q(U,V)=2x.
\label{eq:weighted-cross-profile-common-cost}
\end{equation}
\end{lemma}

\begin{IEEEproof}
See Appendix~\ref{app:automatic-same-profile-priority}.
\end{IEEEproof}

Lemma~\ref{lem:automatic-same-profile-priority} justifies the two phases of the tied-minimum branch.
Phase~1 exhausts the zero-increment pairs satisfying $\mb n(U)=\mb n(V)$. After Phase~1, all residual leaf-depth distributions are distinct, so every residual admissible pair has the common increment $2x$. Hence Lines~7--8 may use
any fixed maximum-cardinality pairing. If the residual-set size is odd, one component remains unpaired.

Consequently, the tied-minimum branch requires only linear component-level work per batch. The
remaining quadratic terms come from updating the leaf-weight states and evaluating partners
in the unique-minimum case. The following theorem gives the running-time complexity of
Algorithm~\ref{alg:minimum-structural-cost-greedy}.

\begin{theorem}[Complexity of the Greedy Policy]
\label{thm:same-profile-greedy-complexity}
With explicit leaf-weight vectors and hash-based grouping by leaf-depth distribution,
Algorithm~\ref{alg:minimum-structural-cost-greedy} runs in $O(N^2)$ time.
\end{theorem}

\begin{IEEEproof}
See Appendix~\ref{app:minimum-cost-greedy-complexity}.
\end{IEEEproof}

\begin{remark}[Global Optimality]
\label{rem:greedy-global-optimality}
Algorithm~\ref{alg:minimum-structural-cost-greedy} retains only one admissible continuation at each
branching state and therefore does not carry a general global-optimality guarantee. A sufficient
condition for global optimality is that the admissible pair be unique at every Huffman stage. In
particular, suppose the current weights are ordered as $w_1\le w_2\le w_3\le\cdots$ and satisfy
$w_2<w_3$ whenever at least three components remain. Then the two smallest component instances form
the unique admissible pair, so the greedy policy follows the unique Huffman merge path and returns the
globally optimal distribution. More generally, the policy is exact whenever every admissible branching
choice produces the same successor reduced state. Outside these conditions, different admissible
continuations may lead to different terminal distributions, and the selected path need not attain the
minimum over all optimal distributions, as also observed in the experiments of
Section~\ref{sec:simulation}.
\end{remark}

\begin{proposition}[leaf-depth distribution Diversity Bound]
\label{prop:profile-diversity-bound}
Under any admissible policy that, within each tied-minimum group, exhausts all pairs $(U,V)$ with $\mb n(U)=\mb n(V)$ before merging pairs with unequal leaf-depth distributions, the number $K$ of distinct leaf-depth distributions in every reachable same-weight group
satisfies, for $N\ge2$,
\begin{equation}
    K\le2\left\lceil\log_2N\right\rceil.
\label{eq:K-logN-bound}
\end{equation}
\end{proposition}

\begin{IEEEproof}
See Appendix~\ref{app:profile-diversity-bound}.
\end{IEEEproof}

This proposition reveals an inherent sparsity in the Huffman merge forest. Although
Algorithm~\ref{alg:minimum-structural-cost-greedy} does not require this bound for its $O(N^2)$
complexity (see Appendix~\ref{app:minimum-cost-greedy-complexity}), it becomes crucial for guaranteeing
polynomial-time performance when the fixed pairing in Phase~2 is replaced by more sophisticated
batch-optimization strategies (see Remark~\ref{rem:possible-greedy-extension}).

\begin{remark}[Possible Extension of the Greedy Policy]
\label{rem:possible-greedy-extension}
With the leaf-depth distribution Diversity Proposition
(Proposition~\ref{prop:profile-diversity-bound}) in place, one can consider a more sophisticated batch
policy.
Suppose that a future design introduces a richer admissible-pair score $f(U,V)$, and let $T_f(N)$
denote the time required to evaluate one score. In a tied-minimum batch $t$ containing
$g_t$ components, one may first evaluate all $\binom{g_t}{2}$ pair scores and then compute a
minimum-cost maximum-cardinality matching. Standard weighted matching requires $O(g_t^3)$ time
~\cite{Edmonds1965Blossom,Gabow1990WeightedMatching,Kolmogorov2009BlossomV}, so the additional
batch-selection cost is
\begin{equation}
    O\bigl(g_t^2T_f(N)+g_t^3\bigr).
\label{eq:matching-extension-batch-cost}
\end{equation}
Since the tied-batch sizes satisfy $\sum_t g_t=O(N)$, a direct implementation over the complete merge
process can require
\begin{equation}
    O\bigl(N^2T_f(N)+N^3\bigr)
\label{eq:matching-extension-unreduced-cost}
\end{equation}
time, and the score-evaluation term can be even larger when $T_f(N)$ grows with $N$.

A more scalable extension would retain the Phase~1 preprocessing that first exhausts pairs with identical leaf-depth distributions and would apply the matching algorithm only to the residual components. Let $K_t$ be the number of distinct residual
leaf-depth distributions in batch $t$, and let
$K_{\max}=2\lceil\log_2N\rceil$. Proposition~\ref{prop:profile-diversity-bound} gives
$K_t\le K_{\max}$, while $\sum_tK_t\le\sum_tg_t=O(N)$. Consequently,
\begin{align}
    \sum_t O\bigl(K_t^2T_f(N)+K_t^3\bigr)
    &\le
    O\left(
       K_{\max}T_f(N)\sum_tK_t
       +K_{\max}^2\sum_tK_t
      \right) \notag\\
    &=
    O\bigl(N\log N\,T_f(N)+N\log^2N\bigr).
\label{eq:matching-extension-profile-reduced-cost}
\end{align}
If $f$ preserves the priority of pairs with identical leaf-depth distributions, this preprocessing is lossless for the batch-local
matching objective. Otherwise, it defines a structured complexity--performance tradeoff. The two
aggregate bounds used in~\eqref{eq:matching-extension-profile-reduced-cost} are established in
Appendices~\ref{app:profile-diversity-bound} and~\ref{app:minimum-cost-greedy-complexity}.
\end{remark}

\section{Experimental Results}
\label{sec:simulation}

This section evaluates the two optimization levels developed in Sections~III and~IV. We first use real-world byte-level corpora to quantify the query-length reduction available within the class of optimal prefix codes and to examine the variation among optimal codeword-length distributions. We then use a structured dyadic-weight model that produces recurrent equal-weight collisions across Huffman stages, thereby providing a controlled setting in which to evaluate exact reduced-state enumeration and Algorithm~3 under richer tie patterns.

For a probability vector $\mb p$, let $\mathcal N_{\mathrm{opt}}$ denote the set of distinct optimal codeword-length distributions, and define
\begin{equation}
\begin{aligned}
Q_{\min}(\mb p)
&\triangleq \min_{\mb n\in\mathcal N_{\mathrm{opt}}}Q(\mb p,\mb n),\\
Q_{\max}(\mb p)
&\triangleq \max_{\mb n\in\mathcal N_{\mathrm{opt}}}Q(\mb p,\mb n),\\
\overline Q(\mb p)
&\triangleq \frac{1}{|\mathcal N_{\mathrm{opt}}|}
\sum_{\mb n\in\mathcal N_{\mathrm{opt}}}Q(\mb p,\mb n).
\end{aligned}
\label{eq:experimental-distribution-statistics}
\end{equation}
These three quantities, as well as the attainable query cost $Q_{\mathrm{alg3}}$ associated with the distribution selected by Algorithm~3, are evaluated through Construction~1. In contrast, the concrete Huffman baselines below are evaluated directly on their prefix trees.

For every instance, let $C_{\mathrm H}$ denote the deterministic Huffman code
obtained by ordering current components first by exact weight and then by
creation order. Under the stable creation-order convention used here, a newly
formed parent is placed after all pre-existing components of the same weight.
This is the standard bottom-merge rule~\cite{Schwartz1964}. Among all Huffman
codes for the same source weights, it yields a codeword-length assignment with
minimum probability-weighted variance~\cite{Kou1982,ForstThorup2000}.
The value $Q\bigl(\mb p,\mb n(C_{\mathrm H})\bigr)$ is the fixed-distribution optimum obtained by applying Construction~\ref{construction:global} to the distribution selected by $C_{\mathrm H}$.

For comparison, we also construct a Canonical Huffman code from the
symbol-wise codeword lengths of $C_{\mathrm H}$~\cite{Schwartz1964}.
Symbols of equal codeword length are ordered by their indices
under the standing probability order, and equal-length codewords are assigned
consecutive binary values. Its average query length is denoted by
$Q_{\mathrm{avg}}^{\mathrm{can}}(C_{\mathrm H})$. Because $Q_{\max}$ is
defined over the fixed-distribution minima, whereas
$Q_{\mathrm{avg}}^{\mathrm{can}}(C_{\mathrm H})$ is the query cost of one
particular tree, the latter is not bounded above by $Q_{\max}$ and may exceed it.

\subsection{Real-World Corpora}

The real-data experiments use eight files from the Calgary,
Canterbury, and Silesia compression corpora. Each byte with nonzero
empirical frequency is treated as one source symbol, and its integer
frequency is used as the Huffman weight.
Table~\ref{tab:real-corpora} reports the results, where $N$ is the
resulting byte-alphabet size.

\begin{table}[t]
\centering
\caption{Query-length statistics for the real-world corpora.}
\label{tab:real-corpora}
\footnotesize
\setlength{\tabcolsep}{1.6pt}
\renewcommand{\arraystretch}{1.05}
\begin{adjustbox}{max width=\textwidth,center}
\begin{tabular}{lrccccccccc}
\toprule
File & $N$ & $L_{\mathrm{avg}}$ & $|\mathcal N_{\mathrm{opt}}|$
& $Q_{\mathrm{avg}}(C_{\mathrm H})$
& $Q_{\mathrm{avg}}^{\mathrm{can}}(C_{\mathrm H})$
& $Q\bigl(\mb p,\mb n(C_{\mathrm H})\bigr)$
& $Q_{\mathrm{alg3}}$ & $Q_{\min}$ & $Q_{\max}$ & $\overline Q$ \\
\midrule
\texttt{book1}        & 82  & 4.561811 & 1 & 4.240806 & 3.330695 & 3.038963 & 3.038963 & 3.038963 & 3.038963 & 3.038963 \\
\texttt{book2}        & 96  & 4.823390 & 1 & 4.517587 & 3.527697 & 3.370788 & 3.370788 & 3.370788 & 3.370788 & 3.370788 \\
\texttt{asyoulik} & 68  & 4.844646 & 1 & 4.407616 & 3.090255 & 2.957030 & 2.957030 & 2.957030 & 2.957030 & 2.957030 \\
\texttt{nci}          & 62  & 2.437641 & 1 & 2.380362 & 2.006197 & 2.004891 & 2.004891 & 2.004891 & 2.004891 & 2.004891 \\
\texttt{webster}      & 98  & 5.003317 & 1 & 4.483429 & 3.516441 & 2.928985 & 2.928985 & 2.928985 & 2.928985 & 2.928985 \\
\texttt{dickens}      & 100 & 4.572736 & 4 & 4.082559 & 2.796759 & 2.786142 & 2.786142 & 2.786142 & 2.786143 & 2.786143 \\
\texttt{alice29}  & 74  & 4.612444 & 6 & 4.275602 & 2.830560 & 2.625456 & 2.625456 & 2.625456 & 2.625535 & 2.625501 \\
\texttt{grammar} & 76 & 4.664338 & 16 & 4.220371 & 2.581295 & 2.572427 & 2.549315 & 2.549315 & 2.629669 & 2.600007 \\
\bottomrule
\end{tabular}
\end{adjustbox}
\end{table}

For all eight sources in Table~\ref{tab:real-corpora},
the reported values satisfy
\[
\begin{aligned}
Q_{\mathrm{avg}}(C_{\mathrm H})
&>Q_{\mathrm{avg}}^{\mathrm{can}}(C_{\mathrm H})>Q\bigl(\mb p,\mb n(C_{\mathrm H})\bigr)
\mathrel{\ge}Q_{\mathrm{alg3}}=Q_{\min}.
\end{aligned}
\]
Relative to the creation-order Huffman tree, the exact optimum
reduces the average query length by $15.8\%$--$39.6\%$,
with an unweighted mean reduction of approximately
$30.9\%$ across the eight sources, while preserving the minimum
average codeword length. Canonicalization captures part of this
gain, reducing $Q_{\mathrm{avg}}(C_{\mathrm H})$ by
$26.83\%$ on average, but its query cost
remains $6.04\%$ above $Q_{\min}$.
Thus, canonicalization can reduce query cost but need not produce
a query-optimal realization, while explicit query-length
optimization yields a further improvement.

Five of the eight sources admit a unique optimal
codeword-length distribution. For \texttt{dickens} and
\texttt{alice29}, the variation in query cost
among optimal distributions is negligible.
The creation-order baseline already selects a
distribution attaining $Q_{\min}$ for each of these seven sources.
Thus, their query-length reduction is achieved entirely
by optimizing the prefix-tree realization of the baseline
distribution.

For \texttt{grammar}, selecting a different optimal codeword-length
distribution yields a further reduction. Algorithm~3 reduces the
average query length relative to
$Q\bigl(\mb p,\mb n(C_{\mathrm H})\bigr)$ by $0.898\%$.
Exact enumeration identifies $16$ optimal codeword-length
distributions and confirms that Algorithm~3 attains $Q_{\min}$
for this source. This result shows that optimizing the realization
of one optimal codeword-length distribution need not exhaust the
available query-length reduction.

\subsection{Structured Dyadic-Weight Distributions}
\label{subsec:structured-dyadic-results}

To expose the distribution-level freedom created by recurrent Huffman ties, we generate integer weights $a_i=2^{\lambda_i}$, where $\lambda_i\in\{0,1,2,3,4\}$ is drawn independently with probability inversely proportional to $a_i$.
Since
$2^\lambda+2^\lambda=2^{\lambda+1}$, merging two equal-weight
components can create a new component whose weight coincides with that
of an existing component at the next level. Such tied-weight collisions
can therefore recur across successive Huffman stages, creating more
admissible merge paths and tending to increase
$|\mathcal N_{\mathrm{opt}}|$. The weights are then normalized to obtain
the source distribution. For each $N\in\{10,20,30,40\}$,
Table~\ref{tab:structured-dyadic-main} reports averages over 500 fully
enumerated instances.

\begin{table}[!htbp]
\centering
\caption{Per-$N$ averages over 500 fully enumerated structured dyadic-weight instances.}
\label{tab:structured-dyadic-main}
\footnotesize
\setlength{\tabcolsep}{2.6pt}
\renewcommand{\arraystretch}{1.05}
\begin{adjustbox}{max width=\textwidth,center}
\begin{tabular}{rccccccccc}
\toprule
$N$ & $L_{\mathrm{avg}}$ & $|\mathcal N_{\mathrm{opt}}|$
& $Q_{\mathrm{avg}}(C_{\mathrm H})$
& $Q_{\mathrm{avg}}^{\mathrm{can}}(C_{\mathrm H})$
& $Q\bigl(\mb p,\mb n(C_{\mathrm H})\bigr)$
& $Q_{\mathrm{alg3}}$ & $Q_{\min}$ & $Q_{\max}$ & $\overline Q$ \\
\midrule
10 & 2.9151 &  3.306 & 2.0851 & 1.8891 & 1.8262 & 1.6746 & 1.5887 & 2.0729 & 1.8673 \\
20 & 3.8321 & 12.648 & 2.6935 & 2.3750 & 2.2029 & 2.1066 & 1.8650 & 2.6786 & 2.3372 \\
30 & 4.3994 & 48.434 & 3.0417 & 2.5705 & 2.3908 & 2.2926 & 2.0237 & 3.0032 & 2.5506 \\
40 & 4.8086 & 79.918 & 3.2299 & 2.8233 & 2.5306 & 2.4198 & 2.0153 & 3.1960 & 2.6830 \\
\bottomrule
\end{tabular}
\end{adjustbox}
\end{table}

Table~\ref{tab:structured-dyadic-main} shows that the average number of optimal codeword-length distributions increases from $3.306$ at $N=10$ to $79.918$ at $N=40$. Over the same range, the average spread $Q_{\max}-Q_{\min}$ increases from $0.4842$ to $1.1807$. Hence, the additional optimal distributions are not merely combinatorially distinct.
They can have materially different minimum query costs.

At the level of the reported per-$N$ means, \[Q_{\mathrm{avg}}(C_{\mathrm H})>Q_{\mathrm{avg}}^{\mathrm{can}}(C_{\mathrm H})>Q\bigl(\mb p,\mb n(C_{\mathrm H})\bigr)>Q_{\mathrm{alg3}}>Q_{\min},\] for every tested alphabet size. The first two gaps demonstrate the benefit of optimizing the tree realization for a prescribed length distribution. In particular, $Q\bigl(\mb p,\mb n(C_{\mathrm H})\bigr)$ is the minimum query cost attainable while preserving the optimal codeword-length distribution selected by $C_{\mathrm H}$. Its gap to $Q_{\min}$ therefore isolates the benefit of distribution selection. Relative to this fixed-distribution optimum, exact selection over all optimal distributions reduces the mean query cost by $13.0\%$--$20.4\%$. At each tested alphabet size, Algorithm~3 also reduces the mean query cost relative to $Q\bigl(\mb p,\mb n(C_{\mathrm H})\bigr)$, although its mean remains $5.4\%$--$20.1\%$ above $Q_{\min}$.

\section{Conclusion}
\label{sec:conclusion}

This paper investigated average query-length minimization over binary prefix codes that attain the minimum
expected codeword length. For a prescribed optimal codeword-length distribution, we derived an explicit tight
lower bound and an $O(N)$-time construction that attains it. We then optimized over all optimal distributions
through exact reduced-state enumeration and proposed an $O(N^2)$ single-path greedy alternative without a
general global-optimality guarantee. On eight files from standard compression corpora, the minimum average query length
was reduced by $15.8\%$--$39.6\%$, with an unweighted mean reduction of approximately $30.9\%$, relative to the
creation-order Huffman baseline while preserving optimal average codeword length. The real-data gains arise primarily from fixed-distribution optimization, with an additional distribution-selection gain on \texttt{grammar}. The structured dyadic-weight experiments further demonstrate the benefit of distribution selection under recurrent Huffman ties. These results show that
structural freedom among optimal prefix codes can improve codeword-boundary identification without
sacrificing compression efficiency.

\appendices

\section{Proof of Theorem~\ref{thm:reduced-state-enumeration-complexity}}
\label{app:reduced-state-general}

For the intermediate output-sensitive analysis, let $R_{\mathrm{st}}$ be the total number of reduced
states processed during the expansion, let $E_{\mathrm{tr}}$ be the total number of generated successor
transitions, and let $M_{\mathrm{dist}}$ be the number of evaluated terminal distributions.

At every stage, a reduced state contains at most $N$ component signatures. Scanning one state and
locating its minimum- and second-minimum-weight groups therefore takes $O(N)$ time. An explicit
leaf-depth distribution has length at most $N$. Hence forming one successor component, removing the two selected signatures from the ordered list, inserting the parent signature at its lexicographic position, updating multiplicities, and hashing the resulting ordered list require $O(N)$ time. Each terminal fixed-distribution evaluation also
takes $O(N)$ time by Theorem~\ref{thm:fixed-assignment-optimum}. Therefore,
\begin{equation}
    O\!\left(
        N\bigl(R_{\mathrm{st}}+E_{\mathrm{tr}}+M_{\mathrm{dist}}\bigr)
      \right)
\label{eq:reduced-state-output-sensitive-complexity}
\end{equation}
is an intermediate output-sensitive upper bound.

For the worst-case bound, consider the unpruned admissible-merge search tree. With $r$ current
components, at most $\binom r2$ unordered pairs can be admissible. Thus the number of complete merge
paths is at most
\begin{equation}
    \prod_{r=2}^{N}\binom r2
    =\frac{N!(N-1)!}{2^{N-1}}
    =2^{O(N\log N)}.
\label{eq:complete-enumeration-worst-case}
\end{equation}
Every path has $N-1$ transitions, so the total numbers of nodes and transitions in the unpruned tree
differ from this path bound by only a polynomial factor. The per-state and per-transition work in
\eqref{eq:reduced-state-output-sensitive-complexity} contributes another polynomial factor.
Reduced-state pruning can only decrease the numbers of states and transitions. Hence the worst-case
running time is $2^{O(N\log N)}$.

\section{Proof of Theorem~\ref{thm:distinct-initial-probabilities}}
\label{app:reduced-state-distinct}

{The proof uses the following generated-weight property. It holds for arbitrary positive initial
probabilities and does not require the pairwise-distinct assumption in
Theorem~\ref{thm:distinct-initial-probabilities}.}

\begin{lemma}[Repeated Generated Weights]
\label{lem:repeated-generated-weight}
Let $s_t$ be the weight of the component created by the $t$-th Huffman merge. Then
\[
    s_1\le s_2\le\cdots\le s_{N-1}.
\]
Moreover, if a value $x$ occurs at least twice in this sequence, then every merge that creates a
component of weight $x$ combines two components of weight $x/2$.
\end{lemma}

\begin{IEEEproof}
Suppose the $t$-th merge selects weights $a_t\le b_t$, so that $s_t=a_t+b_t$. After this merge,
every remaining old component has weight at least $b_t$, and the newly created component also has
weight at least $b_t$. If the next merge selects weights $c_t\le d_t$, then $c_t,d_t\ge b_t$ and
\[
    s_{t+1}=c_t+d_t\ge2b_t\ge a_t+b_t=s_t.
\]
This proves monotonicity.

If $s_t=s_{t+1}=x$, equality holds in both inequalities, so
$a_t=b_t=c_t=d_t=x/2$. Since the generated-weight sequence is nondecreasing, all occurrences of a
fixed value $x$ form a contiguous block. Applying the same equality argument to adjacent merges in
that block shows that every merge creating $x$ combines two components of weight $x/2$.
\end{IEEEproof}

By Lemma~\ref{lem:repeated-generated-weight}, the newly created weights form a nondecreasing sequence.
Suppose they are not strictly increasing, and let $t$ be the first index for which
$s_t=s_{t+1}=x$. The second part of Lemma~\ref{lem:repeated-generated-weight} shows that both merges
combine two components of weight $x/2$. The two components used at merge $t+1$ must already be present
immediately before merge $t$, because merge $t$ creates a component of weight $x$. Hence at least four
components of weight $x/2$ are present immediately before merge $t$.

By the choice of $t$, the component weights created before merge $t$ are pairwise distinct. Thus at
most one previously created component has weight $x/2$. Since the initial probabilities are pairwise
distinct, at most one initial singleton has weight $x/2$. The current multiplicity of $x/2$ is therefore
at most two, a contradiction. Hence the created weights are strictly increasing.

A current weight can occur in at most one unmerged initial component and at most one created component,
so its multiplicity is at most two. Each branching state therefore has at most two children, and there
are at most $N-2$ branching levels. The entire unpruned search tree consequently has at most
\begin{equation}
    1+2+\cdots+2^{N-2}=O(2^N)
\label{eq:distinct-binary-search-tree-size}
\end{equation}
states and transitions. Each explicit reduced-state transition and each terminal fixed-distribution
evaluation costs $O(N)$ time. Thus the running time is $O(N2^N)$. Reduced-state pruning can only
improve this bound.

\section{Proof of Lemma~\ref{lem:automatic-same-profile-priority}}
\label{app:automatic-same-profile-priority}

The proof proceeds in three steps. We first introduce a regularity invariant and establish its closure
when Algorithm~\ref{alg:minimum-structural-cost-greedy} processes a same-weight group. We then use
the generated-weight property in Lemma~\ref{lem:repeated-generated-weight} to show that every
same-weight group reachable under the algorithm is regular. This immediately yields zero increment for
every pair $(U,V)$ with $\mb n(U)=\mb n(V)$ selected in Phase~1. Finally, we establish a layerwise weight property of
Huffman components and combine it with binary-disjointness to show that every pair $(U,V)$ with $\mb n(U)\ne\mb n(V)$ in a tied-minimum group of common weight $x$ has increment $2x$.

For a leaf-depth distribution $\mb n=(n_0,n_1,\ldots)$, define its binary-atom set by
\begin{equation}
    \mathcal B(\mb n)
    \triangleq
    \bigl\{(d,m):\beta_m(n_d)=1\bigr\}.
\label{eq:binary-atom-set}
\end{equation}
An atom $(d,m)$ represents a dyadic block of $2^m$ leaves at relative depth $d$. Since a binary tree
has at most $2^d$ leaves at relative depth $d$, every atom of a valid leaf-depth distribution satisfies
\begin{equation}
    m\le d.
\label{eq:valid-atom-index}
\end{equation}
Two leaf-depth distributions are called \emph{binary-disjoint} if their binary-atom sets are disjoint.

The following invariant captures both the binary-disjointness needed for the increment calculation and
the closure needed for later merges. Call a same-weight group \emph{regular} if
\begin{enumerate}[(i)]
    \item any two distinct leaf-depth distributions in the group are binary-disjoint, and
    \item every leaf-depth distribution occurring more than once has the perfect form
    \[
        \boldsymbol\pi_h=(0,\ldots,0,2^h),
    \]
    whose unique nonzero entry is at relative depth $h$.
\end{enumerate}
Every initial same-weight group is regular because all of its components are singletons with the common leaf-depth distribution $\boldsymbol\pi_0=(1)$.

We next establish the closure property of regular groups. Suppose
Algorithm~\ref{alg:minimum-structural-cost-greedy} processes a regular same-weight group in
Lines~5--8. By condition~(ii), every pair $(U,V)$ with $\mb n(U)=\mb n(V)$ selected in Phase~1 consists of two copies of
some $\boldsymbol\pi_h$, and its parent has leaf-depth distribution $\boldsymbol\pi_{h+1}$. Hence every repeated parent produced
in Phase~1 is again perfect.

After Phase~1, at most one component of each leaf-depth distribution type remains. If residual components $U$ and $V$
have distinct leaf-depth distributions, condition~(i) makes $\mb n(U)$ and $\mb n(V)$ binary-disjoint. Their sum
therefore produces no binary carries, and their parent $W$ has binary-atom set
\begin{equation}
    \mathcal B\bigl(\mb n(W)\bigr)
    =
    \bigl\{(d+1,m):(d,m)\in
    \mathcal B\bigl(\mb n(U)\bigr)\cup
    \mathcal B\bigl(\mb n(V)\bigr)\bigr\}.
\label{eq:weighted-cross-parent-atom-set}
\end{equation}
Different Phase~2 pairs use disjoint child distribution types. Since all distinct
child leaf-depth distributions in the original group have disjoint atom sets, the resulting parent atom sets are also disjoint. A perfect parent $\boldsymbol\pi_{h+1}$ produced in Phase~1 has the single atom
$(h+1,h+1)$. No parent generated in Phase~2 can contain this atom, because that would require a child atom
$(h,h+1)$, contradicting~\eqref{eq:valid-atom-index}. Consequently, the parent leaf-depth distributions generated by
processing a regular same-weight group form another regular group.

It remains to propagate regularity through the complete Huffman process. For each weight $y$, consider
the multiset of all components of weight $y$ that ever appear during the run, including both initial and
generated components. We prove regularity of these multisets by considering the distinct generated
weights in nondecreasing order. A weight occurring only among initial components is regular because all
such components have leaf-depth distribution $\boldsymbol\pi_0$.

Fix a generated weight $y$ and assume that regularity has been established for all smaller generated
weights. If $y$ is generated at least twice, Lemma~\ref{lem:repeated-generated-weight} shows that every
merge creating $y$ combines two components of weight $y/2$. Since generated weights are
nondecreasing and $y/2<y$, no new component of weight $y/2$ can be generated after the first
component of weight $y$ appears. Hence all components that can participate in a merge producing $y$
are already present when the weight-$y/2$ group is processed. Algorithm~\ref{alg:minimum-structural-cost-greedy}
processes this complete group in one execution of Lines~4--8, so all generated weight-$y$ components
are parents produced from that group. The induction hypothesis and the closure property therefore make
the collection of generated weight-$y$ leaf-depth distributions regular. If $y$ is generated only once, the singleton collection containing its generated leaf-depth distribution is trivially regular.

Initial singleton components of weight $y$ may also be present. They all have leaf-depth distribution $\boldsymbol\pi_0$,
whereas every generated component has no leaves at relative depth zero by
\eqref{eq:profile-merge-update}. Thus the singleton atom $(0,0)$ is disjoint from the binary-atom set of every generated leaf-depth distribution, and repetitions of $\boldsymbol\pi_0$ satisfy condition~(ii). Adding the initial components therefore
preserves regularity. This completes the induction. Every current same-weight group is a submultiset of
the corresponding regular collection, and regularity is preserved when components are removed. Hence
every same-weight group reachable under the algorithm is regular.

We can now evaluate a Phase~1 pair $(U,V)$ satisfying $\mb n(U)=\mb n(V)$, and let $W$ be their parent. Since the current same-weight group is regular,
condition~(ii) makes their common leaf-depth distribution the perfect distribution $\boldsymbol\pi_h$, while $W$ has
leaf-depth distribution $\boldsymbol\pi_{h+1}$. For $\boldsymbol\pi_h$, the only active binary digit occurs at
relative depth $d=h$ and has index $m=h$, so its coefficient $d-m$ in
Definition~\ref{def:query-cost-function} is zero. The same holds for
$\boldsymbol\pi_{h+1}$. Therefore
\[
    Q(U)
    =Q(V)
    =Q(W)=0,
\]
and hence
\[
    \Delta Q(U,V)=0.
\]
This proves~\eqref{eq:weighted-same-profile-zero-cost}.

It remains to evaluate pairs $(U,V)$ satisfying $\mb n(U)\ne\mb n(V)$. The rest of the proof shows that every such pair in a
tied-minimum group of common weight $x$ has increment $2x$. For this purpose, we first establish the
following layerwise weight property implied by the Huffman merge history.

Fix a current same-weight group and consider the merge trees rooted at its components. For $d\ge0$, let
$\mathcal V_d$ be the multiset of all nodes at relative depth $d$ in these trees. We claim that, for every $d$, either all nodes
in $\mathcal V_d$ lie in the same current component or all nodes in $\mathcal V_d$ have the same weight.

We prove the claim by induction on $d$. At relative depth zero, the nodes are precisely the component
roots and have the common group weight. Suppose the claim holds at relative depth $d$. If all nodes in
$\mathcal V_d$ lie in the same current component, then the same is true for all nodes in
$\mathcal V_{d+1}$. Otherwise, all nodes in $\mathcal V_d$ have a common weight, say $z_d$. If no node
in $\mathcal V_d$ is internal, then $\mathcal V_{d+1}$ is empty and the claim is vacuous. If exactly one
node is internal, all nodes in $\mathcal V_{d+1}$ are its two children and therefore lie in the same
current component. If at least two nodes are internal, each is the root of a component generated with
weight $z_d$, so the generated weight $z_d$ occurred at least twice. By
Lemma~\ref{lem:repeated-generated-weight}, every such component was created by merging two
components of weight $z_d/2$. Hence all nodes in $\mathcal V_{d+1}$ have weight $z_d/2$, completing
the induction.

In particular, if two distinct components $U$ and $V$ in a current same-weight group both have leaves at
relative depth $d$, then all entries of $\mb p^{(d)}(U)$ and $\mb p^{(d)}(V)$ have one common value.
Indeed, $\mathcal V_d$ then contains leaves in two distinct current components, so the first alternative
of the layerwise weight property is impossible. All nodes in $\mathcal V_d$ therefore have the same
weight, and the weight of a leaf node is its source probability.

We now evaluate a pair $(U,V)$ with $\mb n(U)\ne\mb n(V)$ in a tied-minimum group of common weight $x>0$. Regularity condition~(i) makes them
binary-disjoint. Fix a relative depth $d$ for which $n_d(U)+n_d(V)>0$. If only one of $U$ and $V$ has
leaves at depth $d$, its local probability vector is simply shifted to parent depth $d+1$. If both have
leaves at depth $d$, the layerwise weight property shows that all entries of
$\mb p^{(d)}(U)$ and $\mb p^{(d)}(V)$ have one common value. In either case,
binary-disjointness prevents binary carries. Consequently, when the active powers of two are listed from larger to smaller as in Definition~\ref{def:query-cost-function}, the blocks at parent depth $d+1$ are exactly the child blocks shifted down by one level, with the same probability mass in each block.
Definition~\ref{def:query-cost-function} therefore gives
\begin{align}
&Q\bigl(\mb p^{(d+1)}(W),\mb n^{(d+1)}(W)\bigr) \notag\\
&\quad=
Q\bigl(\mb p^{(d)}(U),\mb n^{(d)}(U)\bigr)
+Q\bigl(\mb p^{(d)}(V),\mb n^{(d)}(V)\bigr) \notag\\
&\qquad
+\bigl\|\mb p^{(d)}(U)\bigr\|_1
+\bigl\|\mb p^{(d)}(V)\bigr\|_1,
\label{eq:weighted-layer-shift-identity}
\end{align}
where the contribution of an empty depth layer is understood to be zero. Summing
\eqref{eq:weighted-layer-shift-identity} over all relevant $d$ and using
\eqref{eq:component-query-cost-layer-decomposition} yields
\begin{align}
    Q(W)
    &=Q(U)
      +Q(V) \notag\\
    &\quad+w(U)+w(V).
\label{eq:weighted-binary-disjoint-shift}
\end{align}
Since $w(U)=w(V)=x$, equation~\eqref{eq:weighted-cross-profile-common-cost} follows.

Combining the two cases, every Phase~1 pair has increment zero, whereas every admissible
such pair has the common positive increment $2x$. Phase~1 therefore consists of strictly
preferred minimum-increment choices.
After Phase~1, all residual leaf-depth distributions are distinct. Each Phase~2 merge creates a parent of weight
$2x>x$, which leaves the current minimum-weight group, while the remaining residual components are
unchanged. Consequently, the consecutive pairing in Lines~7--8 is a sequence of minimum-increment
choices. If the residual-set size is odd, its last component remains unpaired.

\section{Proof of Theorem~\ref{thm:same-profile-greedy-complexity}}
\label{app:minimum-cost-greedy-complexity}

Let $T_{\mathrm{greedy}}(N)$ denote the running time of
Algorithm~\ref{alg:minimum-structural-cost-greedy}. The running time is analyzed in five parts.

\noindent\textit{(i) Priority-queue maintenance.}
Line~3 maintains the minimum-weight group through a priority queue. Across all $N-1$ selected merges,
there are $O(N)$ insertions and deletions, each requiring $O(\log N)$ time. This part therefore costs
$O(N\log N)$.

\noindent\textit{(ii) Selected parent-state updates and hash-based grouping by leaf-depth distribution.}
For a component $U$, let
\begin{equation}
    s(U)\triangleq\sum_{d\ge0}n_d(U)
\label{eq:weighted-state-leaf-count}
\end{equation}
be its number of source leaves. When selected components $U$ and $V$ are merged, forming the parent
leaf-depth distribution, merging the ordered leaf-weight vectors in~\eqref{eq:leaf-weight-merge-update}, computing $Q(W)$,
and caching the leaf-depth distribution hash require
\begin{equation}
    O\bigl(s(U)+s(V)\bigr)
\label{eq:weighted-parent-update-cost}
\end{equation}
time. Let the $t$-th selected merge combine $U_t$ and $V_t$. Charging one unit to each leaf whenever
its current component participates in a selected merge gives
\begin{align}
    \sum_{t=1}^{N-1}O\bigl(s(U_t)+s(V_t)\bigr)
    &=O\left(\sum_{i=1}^{N}d_i\right) \notag\\
    &\le O\bigl(N(N-1)\bigr)
    =O(N^2),
\label{eq:selected-weighted-state-update-cost}
\end{align}
where $d_i$ is the depth of source leaf $s_i$ in the final merge tree.

It remains to bound the component-level grouping operations in tied-minimum batches. Let $g_t$ be the
size of the minimum-weight group in batch $t$, and let $m_t=\lfloor g_t/2\rfloor$ be the number of
merges performed in that batch. Since the complete process performs $N-1$ merges,
$\sum_t m_t\le N-1$. The number of tied-minimum batches is at most $N-1$, and
$g_t\le2m_t+1$. Hence
\begin{equation}
    \sum_tg_t
    \le2\sum_tm_t+|\{t\}|
    \le3(N-1)
    =O(N).
\label{eq:total-tied-group-size}
\end{equation}
Thus all leaf-depth distribution bucket operations add only $O(N)$ component-level work. Together with
\eqref{eq:selected-weighted-state-update-cost}, item~(ii) costs $O(N^2)$.

\noindent\textit{(iii) Fixed-order pairing in tied-minimum batches.}
By Lemma~\ref{lem:automatic-same-profile-priority}, Lines~7--8 do not evaluate or sort residual pair
costs. They only scan the residual set once and merge consecutive components. The work in batch $t$ is
$O(g_t)$, so~\eqref{eq:total-tied-group-size} gives a total of $O(N)$ component-level operations. The
cost of creating the selected parents has already been charged in item~(ii).

\noindent\textit{(iv) Partner-increment evaluation in the unique-minimum case.}
Consider the $t$-th invocation with unique minimum-weight component $U_t$. Let $\mathcal G_{2,t}$ be
the second-minimum group and let $g_{2,t}=|\mathcal G_{2,t}|$. After one partner is selected, every
unselected component in $\mathcal G_{2,t}$ becomes a minimum-weight component and is processed before
it can enter another second-minimum group. Hence every component instance belongs to at most one set
$\mathcal G_{2,t}$, and
\begin{equation}
    \sum_tg_{2,t}=O(N).
\label{eq:unique-minimum-candidate-count}
\end{equation}
For one candidate $V\in\mathcal G_{2,t}$, the hypothetical parent query cost can be evaluated by merging
the ordered probability lists without materializing the parent, in
$O(s(U_t)+s(V))$ time. Thus invocation $t$ costs
\begin{equation}
    O\left(
       g_{2,t}s(U_t)
       +\sum_{V\in\mathcal G_{2,t}}s(V)
    \right).
\label{eq:unique-minimum-score-cost}
\end{equation}
Using $s(U)\le N$ and~\eqref{eq:unique-minimum-candidate-count}, the total is
\begin{align}
    &\sum_t O\left(
       g_{2,t}s(U_t)
       +\sum_{V\in\mathcal G_{2,t}}s(V)
    \right) \notag\\
    &\qquad\le
    O\left(N\sum_tg_{2,t}+N\sum_tg_{2,t}\right)
    =O(N^2).
\label{eq:unique-minimum-total-score-cost}
\end{align}
Only the minimum value is maintained during each scan, so no candidate-list sorting is required.

\noindent\textit{(v) Terminal evaluation and construction.}
Lines~16--18 invoke Construction~\ref{construction:global}, which evaluates the terminal assignment and
constructs the corresponding prefix tree in $O(N)$ time.

Combining the five parts gives
\begin{align}
    T_{\mathrm{greedy}}(N)
    &=O(N\log N)+O(N^2)+O(N)+O(N^2)+O(N) \notag\\
    &=O(N^2).
\label{eq:greedy-total-complexity}
\end{align}

\section{Proof of Proposition~\ref{prop:profile-diversity-bound}}
\label{app:profile-diversity-bound}

We first establish the auxiliary layerwise bound used in the proof of
Proposition~\ref{prop:profile-diversity-bound}.

\begin{lemma}[Layerwise Leaf Bound]
\label{lem:same-profile-layerwise-leaf-bound}
Consider any same-weight group reachable under a policy that exhausts all pairs with identical leaf-depth distributions before
performing merges between components with distinct leaf-depth distributions in each tied-minimum group. Suppose the group contains $K$ distinct leaf-depth distributions,
and select one component instance $T_1,\ldots,T_K$ for each distinct leaf-depth distribution. For $d\ge0$, define
\begin{equation}
    L_d
    \triangleq
    \sum_{a=1}^{K}n_d(T_a).
\label{eq:Ld-definition}
\end{equation}
Then
\begin{equation}
    L_d\le2^{d+1}-1,
    \qquad d\ge0.
\label{eq:Ld-cap}
\end{equation}
\end{lemma}

\begin{IEEEproof}
Retain the actual Huffman merge history of each selected component. For $d\ge0$, let
$\mathcal B_d$ be the multiset of all tree nodes at relative depth $d$ below the selected roots. Each
node in $\mathcal B_d$ is a component instance that occurred earlier in the Huffman process.
For a leaf-depth distribution $\boldsymbol\nu$, let $\mu_d(\boldsymbol\nu)$ be its multiplicity in
$\mathcal B_d$, and define
\begin{equation}
    m_d\triangleq\max_{\boldsymbol\nu}\mu_d(\boldsymbol\nu).
\label{eq:md-definition}
\end{equation}
The selected root leaf-depth distributions are pairwise distinct, so
\begin{equation}
    m_0=1.
\label{eq:md-initial}
\end{equation}

At depth zero, all selected roots have one common weight. Inductively, suppose all nodes in
$\mathcal B_d$ have one common weight $x_d$. If $\mathcal B_d$ contains at least two internal nodes,
at least two generated components of weight $x_d$ occurred in the Huffman run.
Lemma~\ref{lem:repeated-generated-weight} implies that every such component was created by merging two
components of weight $x_d/2$. Hence all nodes in $\mathcal B_{d+1}$ have the common weight $x_d/2$.

Fix a leaf-depth distribution $\boldsymbol\nu$ occurring in $\mathcal B_{d+1}$. All merges between
components with identical leaf-depth distributions $(\boldsymbol\nu,\boldsymbol\nu)$ produce one
common parent leaf-depth distribution. That parent occurs at most $m_d$ times in $\mathcal B_d$,
so the selected parent nodes contain at most $2m_d$ copies of $\boldsymbol\nu$. By the assumed
processing order that exhausts equal-distribution pairs first, a merge between components with
distinct leaf-depth distributions involving $\boldsymbol\nu$ in such a tied-minimum group occurs
only after every possible pair with identical leaf-depth distributions has been removed. At most one
unmatched copy of $\boldsymbol\nu$ then remains. Thus
\begin{equation}
    m_{d+1}\le2m_d+1.
\label{eq:md-recurrence}
\end{equation}
Combining~\eqref{eq:md-initial} and~\eqref{eq:md-recurrence} gives
\begin{equation}
    m_d\le2^{d+1}-1.
\label{eq:md-solution}
\end{equation}
The source leaves at relative depth $d$ are exactly the nodes of singleton leaf-depth distribution $(1)$ in
$\mathcal B_d$. Therefore
\[
    L_d=\mu_d((1))\le m_d\le2^{d+1}-1.
\]

Let $r$ be the first depth, if any, at which $\mathcal B_r$ contains at most one internal node. The
bound at depth $r$ has already been established. If $r=0$, it follows because the selected root leaf-depth distributions
are distinct, so at most one selected root is a singleton. For every $d>r$, all leaves at relative depth
$d$ lie below the single remaining internal node. A binary tree has at most $2^{d-r}$ leaves at distance
$d-r$ from one root, and hence
\[
    L_d\le2^{d-r}\le2^d\le2^{d+1}-1.
\]
This proves~\eqref{eq:Ld-cap}.
\end{IEEEproof}

We now prove the leaf-depth distribution diversity bound stated in
Proposition~\ref{prop:profile-diversity-bound}.

Select one representative component from each of the $K$ distinct leaf-depth distributions and let $L_d$ be defined by
\eqref{eq:Ld-definition}. Every selected component is a full binary merge tree and satisfies relative
Kraft equality:
\[
    \sum_{d\ge0}n_d(T_a)2^{-d}=1,
    \qquad a=1,\ldots,K.
\]
Summing over the selected components gives
\begin{equation}
    K=\sum_{d\ge0}L_d2^{-d}.
\label{eq:K-Kraft-sum}
\end{equation}
The selected components are disjoint components of the current forest, so
\begin{equation}
    \sum_{d\ge0}L_d\le N.
\label{eq:selected-leaf-budget}
\end{equation}

Let $D=\lceil\log_2N\rceil$. By Lemma~\ref{lem:same-profile-layerwise-leaf-bound},
\begin{align}
    \sum_{d=0}^{D-1}L_d2^{-d}
    &\le
    \sum_{d=0}^{D-1}(2^{d+1}-1)2^{-d} \notag\\
    &=2D-2+2^{1-D}.
\label{eq:K-head-bound}
\end{align}
For the remaining depths,~\eqref{eq:selected-leaf-budget} gives
\begin{equation}
    \sum_{d\ge D}L_d2^{-d}
    \le2^{-D}\sum_{d\ge D}L_d
    \le N2^{-D}
    \le1.
\label{eq:K-tail-bound}
\end{equation}
Combining~\eqref{eq:K-Kraft-sum}, \eqref{eq:K-head-bound}, and
\eqref{eq:K-tail-bound} yields
\[
    K\le2D-1+2^{1-D}\le2D,
\]
which proves~\eqref{eq:K-logN-bound}.

\ifCLASSOPTIONcaptionsoff
  \newpage
\fi


\end{document}